\documentclass{aa}
\usepackage{graphicx}
\usepackage{amsmath}
\usepackage[T1]{fontenc}
\usepackage{booktabs}
\usepackage{txfonts}
\usepackage{siunitx}
\usepackage{subcaption}
\usepackage{hyperref}
\usepackage{xcolor}
\usepackage{xspace}
\usepackage{float}

\newcommand{\rj}{\ensuremath{R_\mathrm{J}}\xspace}
\newcommand{\mj}{\ensuremath{M_\mathrm{J}}\xspace}
\newcommand{\rt}{\ensuremath{R_\text{turn}}\xspace} 
\newcommand{\rc}{\ensuremath{R_c}\xspace} 

\newcommand{\rev}[1]{{ #1}}

\begin{document}

\title{Iceline Enrichment and Shadow-Induced Cold Traps in Jupiter’s Circumplanetary Disk}

%\titlerunning{Shadow and Iceline-Driven Volatile Enrichment in Jupiter’s CPD} % Short title for page headers, otherwise error
\author{Antoine Schneeberger\inst{1}\corrauth{aschneeberger@cp.dias.ie} \and  Yannis Bennacer\inst{2}\email{yannis.bennacer@lam.fr} \and Olivier Mousis\inst{3}\email{olivier.mousis@swri.org} }

\institute{
    Astronomy \& Astrophysics Section, School of Cosmic Physics, Dublin Institute for Advanced Studies, 31 Fitzwilliam Place, Dublin D02 XF86, Ireland.
    \and 
    Aix-Marseille Universit\'e, CNRS, CNES, Institut Origines, LAM, Marseille, France
    \and
    Solar System Science and Exploration Division, Southwest Research Institute, 1301 Walnut St, Ste 400, Boulder, CO, USA
}

\date{Received July 9, 2026; accepted March 16, 1997}

\abstract
{\rev{The Galilean satellites preserve a record of the physical and chemical conditions that prevailed in Jupiter's circumplanetary disk (CPD) during their formation. Their pronounced radial gradient in water content, from the nearly dry Io to the ice-rich Ganymede and Callisto, is widely thought to reflect primordial variations in the distribution of volatiles within the CPD.}}
{\rev{We investigate how volatile transport, phase transitions, and disk self-shadowing shape the radial distribution of solids in Jupiter's CPD, and assess their implications for the formation and composition of the Galilean satellites.}}
{\rev{We couple a volatile advection--diffusion model, accounting for the sublimation and condensation of the major volatile species, to a two-dimensional, time-dependent CPD model that incorporates viscous evolution, disk depletion, and irradiation by the young Jupiter. We explore two end-member disk depletion scenarios and investigate the sensitivity of volatile redistribution and particle accumulation to the turbulent viscosity parameter and initial metallicity.}}
{\rev{The disk depletion timescale regulates the efficiency of volatile enrichment. In slowly depleting disks, convergent transport toward the icelines produces long-lived abundance peaks of pure condensates reaching up to twice their initial abundances. In rapidly depleting disks, the volatile reservoir is exhausted before comparable enrichments can develop. However, transient shadow-induced pressure maxima generate dust traps that locally enhance the solid abundance by up to two orders of magnitude, allowing the streaming instability criterion to be satisfied intermittently over time intervals of up to $\sim$50~kyr at low turbulent viscosities. A threefold enhancement of the initial metallicity also enables the criterion to be satisfied near volatile icelines. Furthermore, water ice and refractory material become strongly depleted beyond the centrifugal radius, where the solid inventory can become dominated by condensates of more volatile species.}}
{\rev{Shadow-induced dust traps may constitute preferential sites for satellitesimal formation in rapidly depleting CPDs. The predicted radial distribution of solids favors the formation of the Galilean satellites interior to the centrifugal radius. Depending on the disk depletion scenario, CO$_2$ and NH$_3$ ices could collectively account for $\sim$7--15\% of the building blocks of the icy Galilean satellites by mass. The transient accumulation of water-rich solids within a shadow-induced cold trap near Europa's present-day orbit may also provide a pathway to account for its intermediate water content.}}


\maketitle
\section{Introduction}

The Galilean moons exhibit a pronounced radial density gradient, reflected in a systematic increase in water mass fraction with distance from Jupiter: Io is nearly dry, Europa contains $\sim$10\% water by mass, and Ganymede and Callisto are ice-rich, with water fractions approaching $\sim$50\% \citep{Sch04}. This radial density gradient has been attributed either to post-formation processes, such as tidal heating \citep{Dwyer13} or atmospheric escape \citep{bierson2020}, or to primordial conditions established during satellite formation. Recent results indicate that, if Io accreted solely from hydrated minerals, post-formation processes cannot reproduce its extreme devolatilization \citep{bennacer2026}, reinforcing the classical interpretation that the Galilean moons’ density gradient was inherited during formation within Jupiter’s circumplanetary disk (CPD) \citep{lunine1982,Co84,Co95,canup2002,mousis2004,ronnet2017,shibaike2019,mousis2023,schneeberger2025}. In this framework, volatile-rich pebbles from the protosolar nebula (PSN) entered the CPD and underwent progressive devolatilization during inward drift, through ice sublimation and/or dehydration of phyllosilicates, imprinting a radial compositional gradient prior to accretion. This processed material was subsequently incorporated into the growing moons, yielding water-rich Ganymede and Callisto, a strongly dehydrated Io, and Europa with an intermediate volatile inventory \citep{canup2002,mousis2004,mad21,mousis2023}.

Icelines play a central role in the volatile enrichment of the solids accreted by forming moons. In the PSN, radial drift combined with phase transitions concentrates volatile species at icelines through the ``cold-finger'' effect, leading to enrichments of order $\sim$2--10 relative to protosolar abundances \citep{aguichine2020,schneeberger_evolution_2023,Mou24}. Similar processes have been investigated in CPDs. In Saturn’s CPD, volatile accumulation at icelines produces transient abundance peaks reaching up to $\sim$2 times protosolar values on timescales of $\sim$100 yr before the reservoir becomes depleted \citep{anderson2021}. In the Jovian CPD, the devolatilization of hydrated minerals at the water iceline can instead generate water-rich pebbles enriched by up to $\sim$8 times the initial water abundance, resulting in long-lived water enhancements \citep{mousis2023}. However, in these studies, the transport equations governing vapor-phase trace species are not explicitly coupled to the evolving structure of the CPD. Consequently, the predicted volatile enrichments may not fully capture the outcome of a self-consistent coupling between vapor transport and disk evolution.

Another potential mechanism for volatile enrichment in the CPD is the formation of cold traps generated by disk self-shadowing, whereby the CPD projects a shadow onto itself and locally shields regions from irradiation by the young, hot Jupiter \citep{schneeberger2025}. This reduction in incident radiative flux creates localized temperature minima, causing condensation fronts to shift inward relative to their nominal locations. As a result, such shadow-induced cold traps can stabilize pure volatile condensates even in otherwise thermally warm regions of the CPD \citep{schneeberger2025}. These cold traps may therefore act as sinks for inward-diffusing vapor, enabling the sequestration of volatiles into solids and potentially leading to localized volatile enrichments within the CPD. \rev{The projection of shadows has already been observed in TW~Hya protoplanetary disk \citep{debes2017,teague2022,debes2023} and has been proposed as a mechanism for dust pileup in Jupiter's formation region by \citet{ohno2021}.}

Taken together, these studies highlight both the potential importance of iceline-related processes and the remaining uncertainties associated with volatile transport in CPDs. The goal of this paper is therefore to investigate in detail whether, and under which physical conditions, volatile enrichments can be produced within Jupiter's CPD, \rev{by explicitly modeling the transport of trace species in a disk whose thermodynamic structure evolves with time.} In particular, we examine the relative roles of iceline-driven processes and shadow-induced cold traps, and explore whether these mechanisms can generate radial volatile gradients compatible with the contrasting compositions of the Galilean moons. \rev{To this end, we employ the volatile transport model described in \citet{aguichine_possible_2022}, which incorporates the two-population dust evolution model of \citet{birnstiel_simple_2012}, and couple it with the time-dependent CPD model of \citet{schneeberger2025}.}
%To this end, we employ a volatile transport model depicted in \citet{aguichine_possible_2022}, \rev{which is evolved within the time-dependent CPD model of \citet{schneeberger2025}, and to which we add the two-population dust evolution model of \citet{birnstiel_simple_2012}.} 

\rev{Section~\ref{sec:method} describes the treatment of volatile transport in the evolving CPD.} In Sec.~\ref{sec:results}, we present the results obtained for two end-member disk depletion timescales. We discuss their implications in Sec.~\ref{sec:discussion} and summarize our main conclusions in Sec.~\ref{sec:cls}.
%The model framework and its coupling to the CPD evolution are described in Sec.~\ref{sec:method}. We investigate two end-member cases for the disk depletion timescale, and the corresponding analysis is presented in Sec.~\ref{sec:results}. Sections~\ref{sec:discussion} and \ref{sec:cls} are devoted to the discussion of our results and to the conclusions, respectively.

\section{Method}
\label{sec:method}

\begin{figure*}
\centering
\includegraphics[width=0.9\linewidth]{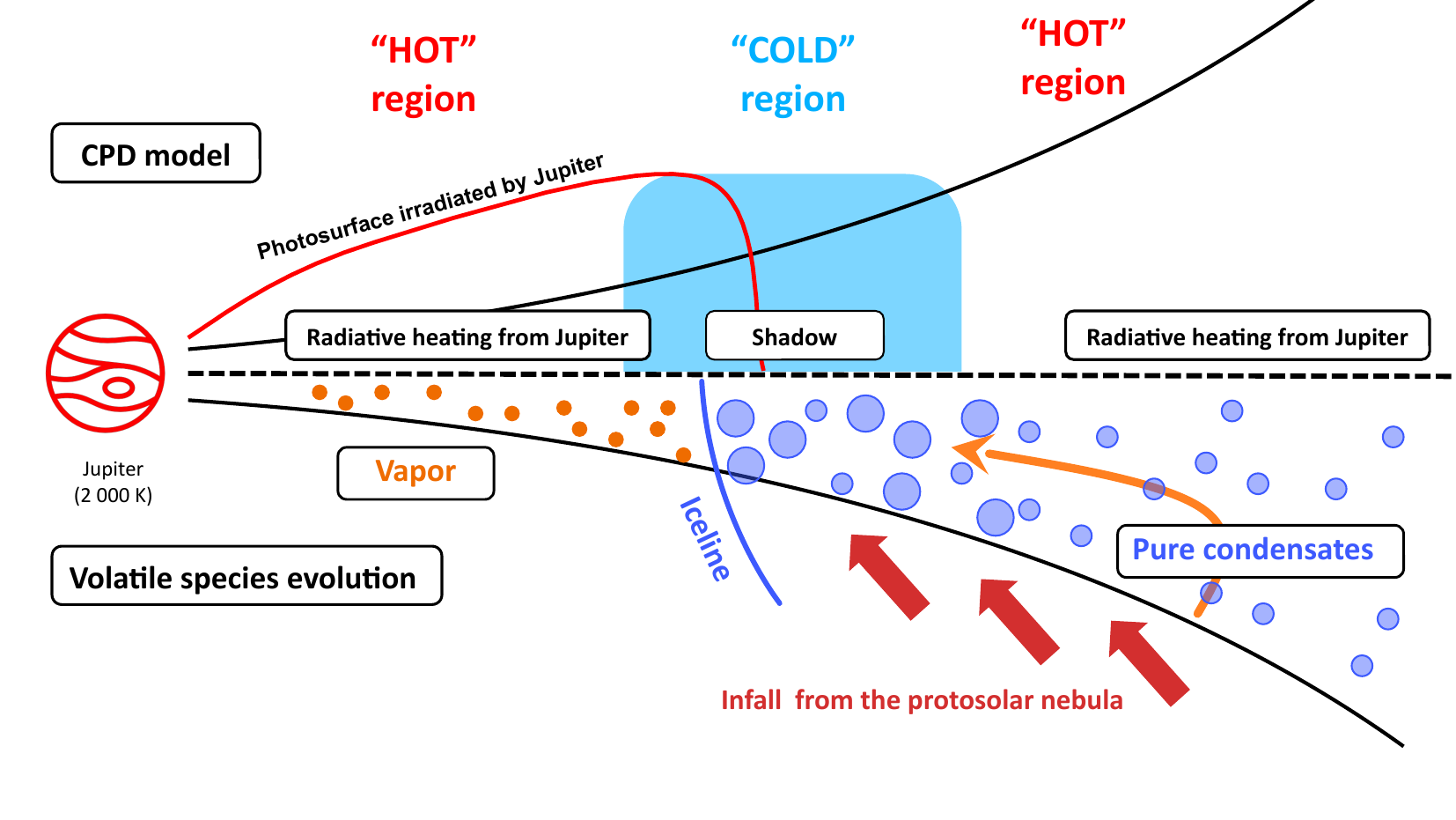}
\caption{Sketch of the CPD model (top) and the volatile species evolution model (bottom). A hot, young Jupiter, with a surface temperature of $\sim$2000~K, heats the surface of the optically thick region of the CPD (red line), which casts a shadow onto the optically thin region (blue-shaded area) and drives localized cooling. Volatile species cycle between the vapor phase (orange dots) and condensed icy pebbles (blue circles). The iceline marks the transition where vapor condenses onto solids and pure condensates sublimate from pebbles. Large pebbles drift inward toward the planet, whereas smaller dust grains remain tightly coupled to the gas and are advected with the flow. }
\label{fig:sketch}
\end{figure*}

We adopt the two-dimensional circumplanetary disk (CPD) model of \citet{schneeberger2025}, using its midplane thermodynamic conditions as the basis for the volatile evolution model of \citet{aguichine_possible_2022}. The two modeling frameworks and their coupling are summarized in Fig.~\ref{fig:sketch}. We briefly describe each framework below.

\subsection{CPD model}
\label{sec:cpd_model}

The CPD model is two-dimensional and axisymmetric, and assumes hydrostatic equilibrium. It is based on the gas-starved disk framework of \citet{canup2002} and builds upon the models developed by \citet{makalkin2014} and \citet{heller2015}. The disk structure is controlled by a time-dependent accretion rate, parameterized following \citet{sasaki2010} as:

\begin{equation}
\dot{M}(t) = \dot{M}_0 \exp{\left(-\frac{t}{\tau}\right)} ,
\label{eq:macc}
\end{equation}

\noindent where $\dot{M}(t)$ denotes the time-dependent accretion rate, expressed in \mj~yr$^{-1}$, and $\dot{M}_0$ is the accretion rate at the end of Jupiter’s runaway accretion phase, when the planet is assumed to have reached 95\% of its final mass. The parameter $\tau$ corresponds to the CPD depletion timescale, which we vary between 20~kyr \citep{mordasini2013}, and 1~Myr \citep{sasaki2010}. 

The thermodynamic structure of the CPD also depends on the effective viscosity of the orbiting gas. We model viscous transport using the $\alpha$-viscosity prescription of \citet{shakura1973}:

\begin{equation}
\nu(r,z) = \alpha \frac{C_\mathrm{s}^2(r,z)}{\Omega_\mathrm{K}(r)},
\label{eq:nu}
\end{equation}

\noindent where $\nu(r,z)$ is the kinematic viscosity at cylindrical radius $r$ from the planet and disk altitude $z$, $C_\mathrm{s}(r,z)$ is the local sound speed, and $\Omega_\mathrm{K}(r)$ is the Keplerian angular frequency at radius $r$. The dimensionless parameter $\alpha$ characterizes the efficiency of angular momentum transport. Observations of protoplanetary disks suggest $\alpha$ values spanning $\sim10^{-5}$ to $10^{-2}$ \citep{villenave2022,flaherty_turbulence_2018,flaherty_measuring_2020,flaherty_evidence_2024}. Because $\alpha$ remains unconstrained for CPDs, we explore values in the range $10^{-4}$–$10^{-2}$ in our model.

In addition to viscous heating, the CPD is irradiated by the young, hot Jupiter, which we model with a surface temperature of $\sim$2000~K and a radius $R_\text{p}$ inflated by 10\% relative to its present-day value \rj. To avoid confusion, all distances to Jupiter are expressed throughout this article in units of Jupiter’s present-day radius, \rj. Planetary irradiation heats the disk photosurface, defined as the altitude at which the vertical optical depth reaches 2/3 and the disk becomes optically thick.

Following the gas-starved disk framework, material is supplied to the CPD at radial distances interior to the centrifugal radius $R_\mathrm{c}$. At $R_\mathrm{c}$, the specific angular momentum of the infalling gas produces a centrifugal force that balances gravity. Gas accreted at radii larger than $R_\mathrm{c}$ therefore flows outward and merges with the meridional circulation originating from Jupiter’s Hill sphere \citep{tanigawa_accretion_2014,szulagyi2017,szulagyi2022,batygin2020}. Because the specific angular momentum of the infalling material is poorly constrained, $R_\mathrm{c}$ is treated as a free parameter. Consistent with previous studies, it is assumed to lie beyond Callisto’s orbit to allow for the formation of all Galilean satellites \citep{canup2002,canup2006}.

We compute the vertical thermal structure of the CPD using a gray-atmosphere radiative transfer treatment within optically thick regions, following the approach of \citet{makalkin2014} and \citet{heller2015}. The resulting temperature structure depends sensitively on the disk opacity: higher opacities lead to more efficient trapping of radiation and higher midplane temperatures. Disk opacity is primarily controlled by the dust content, with increased dust abundances yielding more opaque and hotter disks. Unless stated otherwise, the CPD model adopts the same parameters as in \citet{schneeberger2025}, except for the accretion rate, which follows the time-dependent prescription given by Eq.~\ref{eq:macc}. The full set of model parameters is summarized in Table~\ref{table:init_run}. We consider two CPD depletion timescales: $\tau = 20$~kyr, referred to as the rapid depletion case, and $\tau = 1$~Myr, referred to as the slow depletion case. \rev{These two values are end-members. In the slowly depleting case, $\sim$0.3~\mj of gas flows through the CPD between 50~kyr and 1~Myr, which would raise Jupiter's mass above its present-day value. This case should therefore not be regarded as a realistic accretion history, but as a means to explore the conditions of a hot and massive CPD.}

\begin{table*}[ht]
\caption{Adopted input parameters for the CPD model}
\centering
    \begin{tabular}{llll}
    \hline\hline    Parameter& Value   &Description &References\\
    \hline
    $M_\mathrm{p}$ & 0.95 \mj   &Jupiter's mass& \cite{mordasini2013}\\
    $R_\mathrm{p}$ & 1.1 \rj   &Jupiter's radius& \cite{mordasini2013} \\
    a$_\mathrm{p}$ & 5 AU   &Jupiter distance to the Sun& -- \\
    X$_d$ & 2.45 $\times 10^{-2}$  &PSN metalicity& \cite{lodders_relative_2021}\\
    $\chi$ & $10^{-1}$ --  10  &CPD dust enrichment compared to the PSN& -- \\
    $k_s$ & $0.2$   &Fraction of  absorbed Jupiter’s light at the photosurface & \cite{makalkin1995}\\
    $\alpha$ & $10^{-4}$ -- $10^{-2}$&Viscosity parameter& \cite{lynden-bell1974}\\
    $T_\mathrm{amb}$ & 40 K   &Surrounding PSN temperature& \cite{aguichine2020}\\
    $\mu_g$ & $2.341 \times 10^{-3}$   &CPD gas mean molar mass& \cite{lodders_relative_2021}\\
    $R_c$ & 50 \rj   &Centrifugal radius& -- \\
    $\dot{M}_0$ & $5 \times 10^{-7}$ \mj.yr$^{-1}$ & Inital accretion rate& \cite{sasaki2010}\\
    $\tau$ & $2 \times 10^{4}$ -- $10^{6}$ yr & CPD depletion timescale & \cite{mordasini2013,sasaki2010}\\
    $R_\text{d}$ &  133 \rj & CPD radius & \cite{sasaki2010,heller2015}\\
    \hline
    \end{tabular}
    \label{table:init_run}
\end{table*}

\begin{figure}
    \centering
    \includegraphics[width=\linewidth]{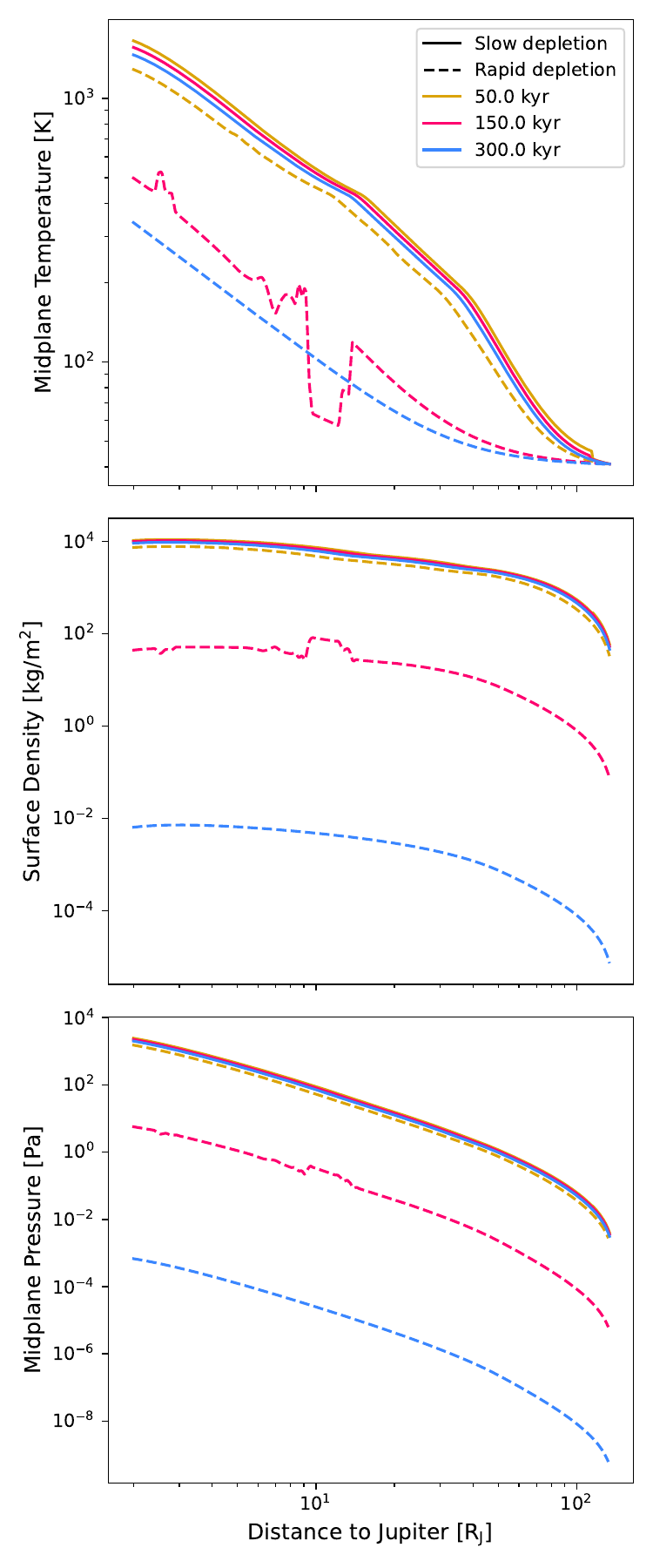}
    \caption{Comparison between slowly depleting (solid lines) and rapidly depleting (dashed lines) CPDs. From top to bottom, the surface density, midplane temperature, and midplane pressure are shown at 50, 150, and 300 kyr after Jupiter’s formation. The two scenarios exhibit markedly different evolutionary behaviors, highlighting the strong impact of the disk depletion timescale.}
    \label{fig:thermo-cond}
\end{figure}

Figure~\ref{fig:thermo-cond} compares the midplane temperature, pressure, and surface density of the CPD in the slow and rapid depletion cases at 50, 150, and 300~kyr after disk formation. Marked differences emerge between the two scenarios at 150 and 300~kyr. Because both the disk mass and surface density scale directly with the accretion rate, the rapid depletion case exhibits a surface density that is up to six orders of magnitude lower than that of the slow depletion case after 300~kyr. In addition, the midplane temperature of the slow depletion disk decreases by at most $\sim$200~K over 300~kyr, whereas the rapid depletion disk cools by up to $\sim$1200~K over the same period. The dominant heating mechanisms also differ between the two cases. In the slow depletion scenario, viscous heating controls the CPD thermal structure throughout the 300~kyr evolution. In contrast, the rapid depletion case transitions from viscous heating to heating dominated by planetary irradiation after $\sim$100~kyr. During this transition, self-shadowing of the CPD produces a localized temperature decrease of $\sim$100~K at radial distances centered around $\sim$10~\rj at 150~kyr. 

\rev{The thermal structure of the CPD is computed prior to the volatile transport simulations and evolves independently of the redistribution of solids and volatiles. The opacity is derived from the the opacity table of \citet{makalkin1995}, scaled with an a priori dust enrichment factor $\chi$ compared to the PSN protosolar value. This parameter is used solely to scale the opacity in the precomputed disk profiles and is held spatially uniform and constant in time for a given profile calculation as detailed in \citet{schneeberger2025}. The coupling is therefore one-way: the evolving CPD structure governs the transport of solids and volatiles, but the resulting local variations in solid abundance do not feed back into the disk opacity or thermal structure. The implications of this assumption are discussed in Sec.~\ref{sec:discussion}.}

\subsection{Volatile transport model}
\label{sec:volatile_model}

We employ the volatile transport model of \citet{aguichine_possible_2022} to simulate the coupled evolution of 11 volatile species, namely H$_2$O, CO, CO$_2$, CH$_4$, N$_2$, NH$_3$, H$_2$S, PH$_3$, Ar, Xe, and Kr, in both their vapor and pure condensate phases. These species represent the primary carriers of carbon, oxygen, nitrogen, sulfur, and phosphorus in icy solids. The model tracks volatile transport through the advection and diffusion of gas and solid particles, together with phase transitions driven by vaporization and condensation at the respective condensation fronts (icelines).

The temporal evolution of any species $i$, coupled to the CPD, is governed by the following advection--diffusion equation \citep{aguichine2020}:
\rev{
\begin{equation}
\frac{\partial \Sigma_i}{\partial t} + \frac{1}{r}\frac{\partial}{\partial r} \left[ r \left(\Sigma_i v_i - D_i \Sigma_\mathrm{g} \frac{\partial}{\partial r} \left( \frac{\Sigma_i}{\Sigma_\mathrm{g}} \right) \right) \right] - \dot{Q}_i = 0 ,
\label{eq:adv_diff}
\end{equation}
}
\noindent where $\Sigma_i$ is the surface density of species $i$, $v_i$ is its radial velocity, $D_i$ its diffusivity, and $\dot{Q}_i$ is a source term describing mass exchange between the vapor and pure condensate phases through vaporization and condensation. The gas velocity and diffusivity are prescribed by the CPD model.

The source term $\dot{Q}_i$ governing phase changes of species $i$ is determined by its equilibrium vapor pressure. The formulations for the equilibrium pressures are taken from \citet{fray_sublimation_2009} and \citet{wagner_new_2011}, as compiled in \citet{schneeberger_evolution_2023}. The equilibrium vapor pressure is then compared to the partial pressure of the species:

\begin{equation}
P_{\text{v},i} = \frac{\Sigma_{\text{vap},i} RT}{\sqrt{2\pi} \, \mu_i H}
\end{equation}

\noindent where $\Sigma_{\text{vap},i}$ is the surface density of species $i$ in the vapor phase, $R$ is the ideal gas constant, $T$ is the temperature, $\mu_i$ is the molar mass of the species, and $H$ is the CPD scale height. 

A species $i$ undergoes condensation when its partial pressure exceeds the corresponding equilibrium vapor pressure, $P_{\mathrm{eq},i}$. This process produces a source term for the pure condensate phase and a sink term for the vapor phase. The condensation rate is given by

\begin{equation}
\dot{Q}_{\text{cond},i} = \min \left(  ( P_\text{v} - P_{\text{eq},i} ) \frac{2 H \mu_i}{RT \Delta t}; \frac{\Sigma_{\text{vap},i}}{\Delta t} \right),
\end{equation}

\noindent where $\Delta t $ is the timestep.

Conversely, if the vapor pressure falls below the equilibrium pressure, the pure condensate of species  $i$ undergoes vaporization, leading to a source term for the vapor phase and a sink term for the pure condensate phase. The sink rate is given by 

\begin{equation}
    \dot{Q}_{\text{vap},i} = \min \left(   \sqrt{\frac{8 \pi \mu_i}{RT}} \frac{3}{\pi \bar{a} \bar{\rho}} P_{\text{eq},i} \Sigma_{\text{solid},i} ; \frac{\Sigma_{\text{solid},i}}{\Delta t}\right),
    \label{eq:qvap}
\end{equation}

\noindent where $\Sigma_{\text{solid},i}$ denotes the surface density of the pure condensate phase of species  $i$,  $\bar{a}$ is the mean grain size and $\bar{\rho}$ is the material density of the grains.

In addition to vaporization and condensation processes, we account for the infall of volatile species from the PSN onto the CPD through the accretion of nebular material at radial distances smaller than $R_\text{c}$. Assuming a molar abundance $x_{0,i}$ of species $i$ in the surrounding PSN, the corresponding source term associated with infalling material is given by

\begin{equation}
\dot{Q}_{\text{acc},i} = 
\begin{cases}
\frac{x_{0,i} \mu_i}{\mu_\text{g}}  \frac{\dot{M}}{\pi R_\text{c}^2} & r \leq R_\text{c}\\ 
0 & r > R_\text{c},
\end{cases}
\label{eq:vol_acc}
\end{equation}

\noindent where $\mu_\text{g}$ is the mean molar mass of the gas, taken to be 2.34 g.mol$^{-1}$  \citep{lodders_relative_2021}. 

When species $i$ is in the vapor phase, its radial velocity and diffusivity are assumed to be equal to the gas radial velocity, $v_\mathrm{g}$, and the gas viscosity, $\nu$, respectively. Following the prescription of \citet{canup2002}, the radial velocity of the CPD gas can be expressed as:

\begin{equation}
v_\text{g}(r) = \frac{F(r)}{2  \pi r \Sigma_\text{g}},
\end{equation}

\noindent where $\Sigma_\mathrm{g}$ is the gas surface density and $F(r)$ is the gas mass flux at radius $r$, taken to be positive for outward flow and negative for inward flow. Following the prescription of \citet{canup2002}, the gas mass flux at radial distances smaller than $R_\text{c}$ is given by

\begin{equation}
    F(r<R_\text{c}) =  \dot{M} \left[ -1  + \left(\frac{r}{R_\text{c}}\right)^2 +  \frac{ \frac{4}{5} \left(  \frac{R_\text{c}}{R_\text{p}} \right)^{1/2} + \frac{1}{5}  \left(\frac{R_\text{p}}{R_\text{c}}\right)^2  - 1 }{ \left(  \frac{R_\text{d}}{R_\text{p}} \right)^{1/2 } -1 } \right].
    \label{eq:flux_r_lt_rc}
\end{equation}

\noindent At radial distances larger than $R_\text{c}$, the gas mass flux becomes

\begin{equation}
    F(r>R_\text{c}) =  \dot{M}\left[ \frac{ \frac{4}{5} \left(  \frac{R_\text{c}}{R_\text{p}} \right)^{1/2} + \frac{1}{5}  \left(\frac{R_\text{p}}{R_\text{c}}\right)^2  - 1 }{ \left(  \frac{R_\text{d}}{R_\text{p}} \right)^{1/2 } -1 }\right].
    \label{eq:flux_r_gt_rc}
\end{equation}

The expression adopted for the CPD gas radial velocity differs from that used by \citet{anderson2021}, who approximated the gas motion using the disk viscous expansion speed. Although both formulations yield comparable absolute values of the radial velocity, the viscous expansion prescription enforces a monotonic radial flow and therefore does not capture the change of sign in the gas radial velocity at the centrifugal radius $R_c$. As a result, it fails to reproduce the outward radial transport of gas expected in the outer regions of the CPD ($r$ > $R_c$), which is naturally accounted for in the formulation adopted here. 

The gas mass flux does not reverse sign exactly at $r$ = $R_\mathrm{c}$, but instead at a smaller radius, hereafter referred to as the turnover radius, $R_\mathrm{turn}$. Solving Eq. \ref{eq:flux_r_lt_rc} for $F(r<R_\text{c}) = 0$ gives

\begin{equation}
    R_\mathrm{turn} = R_\mathrm{c}
    \left[1 -\frac{\frac{4}{5}\left(\frac{R_\mathrm{c}}{R_\mathrm{p}}\right)^{1/2}+\frac{1}{5}\left(\frac{R_\mathrm{p}}{R_\mathrm{c}}\right)^2-1}{\left(\frac{R_\mathrm{d}}{R_\mathrm{p}}\right)^{1/2}-1}\right]^{1/2}< R_\mathrm{c}.
\label{eq:flux_0}
\end{equation}

\noindent For the nominal model parameters listed in Table \ref{table:init_run}, adopting ($R_\mathrm{c}=50,R_\mathrm{J}$) yields a turnover radius of ($R_\mathrm{turn}=37,R_\mathrm{J}$).

\subsection{Dust and pebbles evolution}
\label{sec:two_pop}

\rev{When species are in the solid phase, their radial velocity and diffusivity, are computed with the two-population dust evolution model of \citet{birnstiel_simple_2012}. This model approximates the grain size distribution by two representative populations: a population of small grains of fixed size $a_0$, which remain tightly coupled to the gas, and a population of pebbles of size $a_1$, which corresponds to the largest size attainable under the local disk conditions. We adopt $a_0 = 0.1~\mu$m, a fragmentation velocity $v_\mathrm{frag} = 10$~m~s$^{-1}$, and a uniform material density $\rho_\mathrm{s} = 500$~kg~m$^{-3}$ for all solids, based on the high porosity of dusts measured in comets \citep{turrini2019}.

All quantities are evaluated at the disk midplane. At a time $t$ after the onset of volatile evolution, the particle size resulting from dust growth, $a_1$, is given by

\begin{equation}
    a_1 = a_0 \exp{\left(\frac{t}{\tau_\mathrm{grow}}\right)},
    \label{eq:growth}
\end{equation}

\noindent where $a_0$ is the initial particle size and $\tau_\mathrm{grow}$ is the characteristic growth timescale, expressed as

\begin{equation}
    \tau_\mathrm{grow} = 
    \frac{4 \Sigma_\mathrm{g}}
    {\sqrt{3} \epsilon_\mathrm{g} \Sigma_\mathrm{solid} 
    \Omega_\mathrm{K}},
\end{equation}

\noindent with $\epsilon_\mathrm{g}$ denoting the efficiency of dust growth through mutual sticking, which is set to 0.5 \citep{lambrechts2014b}.

The corresponding Stokes number, $\mathrm{St}_\mathrm{grow}$, is computed from the particle size $a_1$, accounting for the transition between the Epstein and Stokes drag regimes:

\begin{equation}
    \mathrm{St}_\mathrm{grow} = 
    \begin{cases}
        \sqrt{2\pi} \frac{a_1 \rho_\mathrm{b}}{\Sigma_\mathrm{g}} 
        & \text{if } a_1 \leq \frac{9}{4}\lambda, \\[4pt]
        \frac{8}{9} \frac{a_1^2 \rho_\mathrm{b} c_\mathrm{s}}
        {\Sigma_\mathrm{g} \nu} 
        & \text{if } a_1 > \frac{9}{4}\lambda,
    \end{cases}
    \label{eq:stokes}
\end{equation}

\noindent where $\lambda$ is the molecular mean free path of the gas.

The top and bottom lines of Eq. \ref{eq:stokes} correspond to the Epstein and Stokes regimes, respectively. The limit between both regimes is fixed by the gas mean free path $\lambda = \sqrt{\pi/2}  \cdot \nu / c_\mathrm{s}$, computed by equating the two terms in Eq.(\ref{eq:stokes}). The term $\rho_{\mathrm{b}}$ is the pebbles mean bulk density, since we choose a uniform bulk density $\rho_s$ for all solids, $\rho_b = \rho_s$.

The growth of dust grains into pebbles can be limited by three processes: fragmentation induced by turbulent collisions, fragmentation induced by collisions arising from differential radial drift, and rapid radial drift, which removes pebbles before they can grow further when their radial drift timescale becomes shorter than their growth timescale. Following \citet{birnstiel_simple_2012}, these processes define three limiting Stokes numbers. The limit imposed by turbulence-induced fragmentation is given by

\begin{equation}
    \mathrm{St}_\mathrm{frag} = f_\mathrm{f} \frac{v_\mathrm{frag}^2}{3 \alpha C_\mathrm{s}^2},
    \label{eq:stfrag}
\end{equation}

\noindent while the limit associated with fragmentation induced by differential radial drift is

\begin{equation}
    \mathrm{St}_\mathrm{df} = \frac{v_\mathrm{frag} v_\mathrm{K}}{(1-N) C_\mathrm{s}^2} \frac{1}{|\gamma|}.
    \label{eq:stdf}
\end{equation}

\noindent Finally, the limit imposed by rapid radial drift is expressed as

\begin{equation}
    \mathrm{St}_\mathrm{drift} = f_\mathrm{d} \frac{\Sigma_\mathrm{solid}}{\Sigma_\mathrm{g}} \frac{v_\mathrm{K}^2}{C_\mathrm{s}^2} \frac{1}{|\gamma|}.
    \label{eq:stdrift}
\end{equation}

\noindent Here, $v_\mathrm{K}$ is the Keplerian velocity, $v_\mathrm{frag}$ is the fragmentation threshold velocity, and $\gamma = \mathrm{d}\ln P/\mathrm{d}\ln r$ is the logarithmic radial gradient of the midplane gas pressure. We adopt the values $f_\mathrm{f} = 0.37$, $f_\mathrm{d} = 0.55$, and $N = 0.5$ from \citet{birnstiel_simple_2012}. The pebble Stokes number is then determined by the minimum of the Stokes number attained through growth and the three limiting Stokes numbers:

\begin{equation}
    \mathrm{St}_1 = \min\left(\mathrm{St}_\mathrm{grow}, \mathrm{St}_\mathrm{frag}, \mathrm{St}_\mathrm{df}, \mathrm{St}_\mathrm{drift}\right).
    \label{eq:st1}
\end{equation}

The mass partitioning between the two populations is prescribed locally through the pebble mass fraction $f_\mathrm{m}$, with $f_\mathrm{m} = 0.97$ in the drift-limited regime and $f_\mathrm{m} = 0.75$ in the fragmentation-limited regime \citep{birnstiel_simple_2012}. Mass exchange between the two populations through grain growth and fragmentation is therefore not explicitly resolved but implicitly accounted for through the local and instantaneous adjustment of $f_\mathrm{m}$ to the prevailing growth regime.

For particles of a given size, $a$, and Stokes number, St, the diffusion coefficient is given by:
\begin{equation}
D_\mathrm{s} = \frac{D_\mathrm{g}}{1 + \mathrm{St}^2}.
\end{equation}

\noindent The dust radial velocity is expressed as the sum of gas drag and drift velocities :

\begin{equation}
v_\mathrm{s} = \frac{1}{1 + \mathrm{St}^2}v_\mathrm{g} + \frac{2 \mathrm{St}}{1 + \mathrm{St}^2}v_{\mathrm{drift}},
\end{equation}
where the drift velocity is \citep{weidenschilling1997}:
\begin{equation}
v_{\mathrm{drift}} = \frac{c_\mathrm{s}^2 \gamma}{v_\mathrm{K}} 
\end{equation}
 
\noindent \rev{The diffusion coefficients and radial velocities of solids are computed separately for the small and large particle populations, characterized by sizes $a_0$ and $a_1$, respectively. The effective diffusion coefficient, $D_{\mathrm{s}}$, and radial velocity, $v_{\mathrm{s}}$, governing the evolution of the solid surface densities are then obtained by mass-weighted averaging over the two populations:}

%\noindent The diffusion coefficient and radial velocity of solids are computed for the small and the large populations, that is, for particles of sizes $a_0$ and $a_1$. The diffusion coefficient, $D_{\mathrm{s}}$, and radial velocity $v_{\mathrm{s}}$ used to evolve surface densities of solids are then given by mass-averaged diffusivities and velocities of the small and large population:

\begin{equation}
\begin{cases}
    v_{\mathrm{s}}= f_\mathrm{m} v_{\mathrm{d},a_1} + (1-f_\mathrm{m}) v_{\mathrm{d},a_0}.\\
    D_{\mathrm{s}}= f_\mathrm{m} D_{\mathrm{d},a_1} + (1-f_\mathrm{m}) D_{\mathrm{d},a_0}.
\end{cases}
\end{equation}
}
\subsection{Fiducial initial abundances} 
\label{sec:init_abund}

\rev{In this study, variations in CPD composition are implemented solely through a uniform scaling relative to protosolar abundances, while the relative partitioning among species is kept fixed. The adopted fiducial protosolar abundances follow the framework of \citet{schneeberger_evolution_2023}, with the initial elemental abundances of oxygen, carbon, nitrogen, phosphorus, sulfur, argon, krypton, and xenon taken from \citet{lodders_relative_2021}. Carbon is partitioned among CO, CO$_2$, and CH$_4$, with the remaining oxygen forming H$_2$O. The relative abundances of the carbon-bearing species are calibrated using the production rate ratios measured by the ROSINA instrument for comet 67P/Churyumov-Gerasimenko \citep{leroy2015}, yielding a CO:CO$_2$:CH$_4$ ratio of 10:4:1. Nitrogen is assumed to be distributed equally between N$_2$ and NH$_3$, adopting an N$_2$:NH$_3$ ratio of 1:1, as predicted by thermochemical models that account for both the catalytic role of Fe-bearing grains and the kinetics of N$_2$ conversion to NH$_3$ in the PSN \citep{fegley2000, mousis_determination_2009}. Finally, sulfur is assumed to be equally partitioned between H$_2$S and refractory sulfide components \citep{pasek2005}. All adopted abundances are summarized in Table~\ref{tab:abundances}. An initial rock-to-ice mass ratio of unity is also assumed. }
\begin{table}
    \centering
    \caption{Adopted species abundances based on a protosolar elemental composition.}
    \begin{tabular}{lc}
    \hline
    \hline
    Volatile species &  (X/H$_2$) \\
    \hline
    \smallskip
     H$_2$O & $8.86 \times 10^{-4}$\\
     CO & $2.42 \times 10^{-4}$\\ 
     CO$_2$ & $9.68 \times 10^{-5}$\\ 
     CH$_4$ & $2.42 \times 10^{-5}$\\ 
     N$_2$ & $5.81 \times 10^{-5}$\\ 
     NH$_3$ & $5.81 \times 10^{-5}$\\ 
     H$_2$S & $1.74 \times 10^{-5}$\\ 
     PH$_3$ &$6.62 \times 10^{-7}$ \\ 
     Ar & $7.78\times 10^{-6}$\\ 
     Xe & $4.38\times 10^{-10}$\\ 
     Kr & $ 4.08 \times 10^{-9}$\\
     \hline
    \end{tabular}
    \label{tab:abundances}
\end{table}

\subsection{Numerical setup}

\rev{The transport equation (Eq.~\ref{eq:adv_diff}) is solved for each species and phase using a conservative finite-volume scheme with explicit Euler time integration. The computational domain consists of a one-dimensional logarithmically spaced radial grid extending from 2 to 133~\rj with 400 cells. Advective fluxes are computed using a second-order upwind scheme with a van Leer flux limiter, while diffusive fluxes are evaluated using centered finite differences.At each time step, the source terms associated with vaporization and condensation are evaluated before solving the transport equation. Time steps are defined as the minimum between the Courant–Friedrichs–Lewy (CFL) condition, for advection stability, and the diffusion stability criteria. Such that the time step is the global minimum over the computation grid of the condition:}

\begin{equation}
    \Delta t = \min{\left(\frac{\Delta r_j}{|v_j|}; \frac{\Delta r_j^2}{D_j}\right)}
    \label{eq:tinmestep}
\end{equation}
\noindent \rev{where $j$ denote the cell's index.}  

\rev{Outflow-only boundary conditions are imposed at both edges of the computational domain. Material crossing the inner boundary is assumed to be accreted by Jupiter, whereas material crossing the outer boundary is lost from the CPD. No material is allowed to enter the computational domain through either boundary, and the infall source term is therefore the sole external supply of volatiles.}

\rev{The simulations start at 50~kyr with radially uniform volatile abundances set to the initial values listed in Table~\ref{tab:abundances}. Throughout the simulations, the physical structure of the CPD is updated using precomputed disk profiles available at intervals of 1~kyr. The relevant physical quantities are obtained by linear interpolation in time between successive snapshots.}

\section{Results}
\label{sec:results}

We present the results of the volatile transport simulations in the CPD under different evolutionary regimes. The analysis is structured around two end-member disk depletion scenarios, a slowly depleting disk and a rapidly depleting one. We then explore the sensitivity of the results to variations in the turbulent viscosity parameter $\alpha$ and to changes in the composition of the accreted material. In all cases, we examine the radial and temporal evolution of volatile enrichments in both the vapor and pure condensate phases, as well as the corresponding behavior of the condensation fronts within the disk.

\subsection{Slowly depleting disk}
\label{sec:slow_depletion}

\begin{figure*}
\centering
\includegraphics[width=1\linewidth]{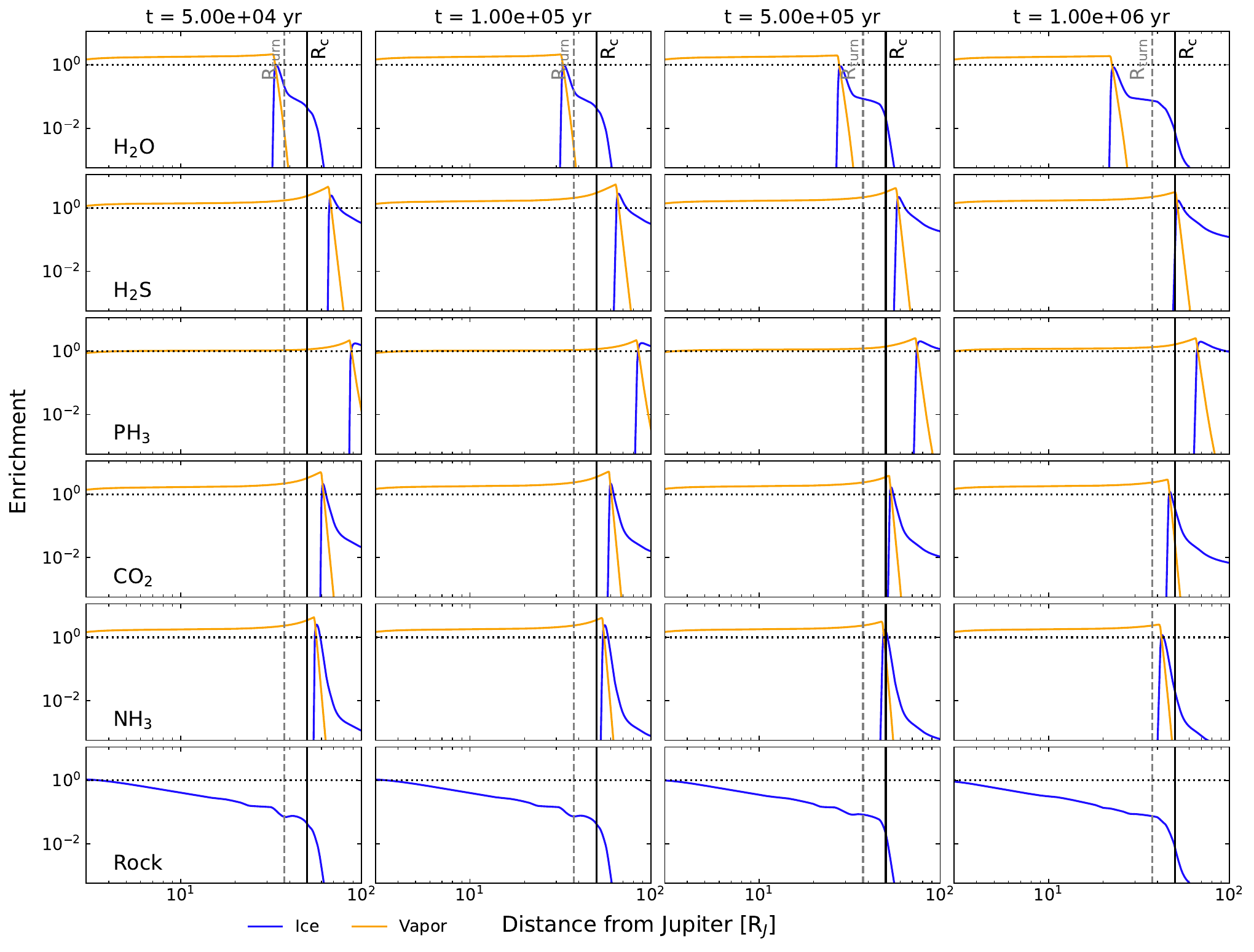}
\caption{Enrichment of volatile species relative to their initial abundances in the slowly depleting model, assuming the initial abundances listed in Table~\ref{tab:abundances}. From top to bottom, the panels show H$_2$O, H$_2$S, PH$_3$, CO$_2$, NH$_3$ and \rev{Rock}. From left to right, the columns correspond to evolutionary times of 50, 100, 500, and 1000 kyr. Blue and orange solid lines denote the enrichment profiles of the ice and vapor phases, respectively, the vertical gray dashed and black lines are \rt and \rc, and the horizontal gray dotted line denote an enrichment factor of unity. }
\label{fig:panel_slow_acc}
\end{figure*}

Assuming the aforementioned fiducial CPD composition, Fig.~\ref{fig:panel_slow_acc} illustrates, for the slowly depleting scenario in which the disk dissipate wihtin $\sim$10~Myr, the enrichment factors of both the vapor and pure condensate phases relative to the initial abundances of the species. Only species that condense under the thermodynamic conditions prevailing in the CPD are shown, namely H$_2$O, H$_2$S, PH$_3$, CO$_2$, and NH$_3$, together with the rock phase. All other species remain in the vapor phase because their condensation temperatures lie below 40~K, the minimum temperature reached in the CPD. 

The figure illustrates how the transport of volatile species depends on the locations of their icelines relative to \rt and \rc, located at 37~\rj\ and 50~\rj, respectively, which divide the CPD into three dynamical regions. Vapor always follows the gas flow, whereas the transport of solids depends on their aerodynamic coupling to the gas, which is determined by the particle sizes predicted by our dust-evolution model. Small grains remain well coupled to the gas and are advected with it, while sufficiently large particles (pebbles) decouple from the gas and undergo inward radial drift. Inside \rt, the disk accretes material from the PSN, and both vapor and solids are transported inward. Between \rt\ and \rc, the disk continues to accrete from the PSN, but the gas, and therefore the vapor, flows outward, whereas pebbles remain decoupled and continue to drift inward. Beyond \rc, the disk no longer accretes material from the PSN: vapor continues to flow outward, while solids remain sufficiently large to drift inward near \rc, but become progressively smaller with increasing distance from the planet. Beyond $\sim$70~\rj, they are again well coupled to the gas and are transported outward with the gas flow.

When the iceline lies in the innermost region of the CPD, inside \rt, as is the case for H$_2$O, both vapor and ice particles are transported inward while remaining within \rc. Because H$_2$O ice particles remain sufficiently large to stay aerodynamically decoupled between \rt\ and \rc, they continue to drift inward throughout this region. Consequently, since the CPD accretes material from the PSN only inside \rc\ and H$_2$O is transported exclusively inward, the outer disk beyond \rc becomes progressively depleted in H$_2$O (Fig.~\ref{fig:panel_slow_acc}). As a result, the H$_2$O abundance enhancement at the iceline never exceeds its initial value at any epoch.

When the iceline is located between \rt\ and \rc, or in the outer disk beyond \rc but inside $\sim$70~\rj, vapor flows outward from the inner CPD while pebbles, which remain sufficiently large to stay decoupled from the gas, drift inward toward the iceline. This convergent transport of vapor and solids produces abundance enhancements at the iceline, reaching up to twice the initial abundance. In both cases, the outer disk becomes strongly depleted in the volatile species beyond \rc, or beyond the iceline when it lies outside \rc.

Finally, when the iceline lies beyond $\sim$70~\rj, as is the case for PH$_3$, ice particles remain small enough to stay coupled to the gas and are therefore transported outward together with the vapor. Vapor supplied from the PSN and accreted by the CPD between \rt and \rc is carried outward until it reaches the iceline, where it condenses onto the outward-moving grains. The resulting local enhancement in ice abundance promotes pebble growth, allowing particles to become sufficiently large to decouple from the gas and drift inward. This creates a narrow zone of convergent transport immediately interior to the iceline, producing a local abundance maximum of up to twice the initial abundance. \rev{However, the radial extent of the region over which this convergence occurs is less than 1~\rj.}

Because of the slow thermal evolution of the CPD, the icelines of volatile species migrate inward only gradually over 1~Myr. The H$_2$O iceline moves from 41~\rj at 50~kyr to 22~\rj after 1~Myr, whereas the H$_2$S and PH$_3$ icelines shift from 79 to 51~\rj and from 87 to 66~\rj, respectively. The CO$_2$ and NH$_3$ icelines migrate more modestly, from 60 to 46~\rj and from 55 to 48~\rj, respectively. Consequently, only the H$_2$O iceline crosses Callisto's present-day orbit at 27~\rj, while the condensates of all other volatile species remain confined to more distant regions of the disk throughout the modeled evolution.

\subsection{Rapidly depleting disk}
\label{sec:rapid_depletion}

\begin{figure*}
    \centering
    \includegraphics[width=1\linewidth]{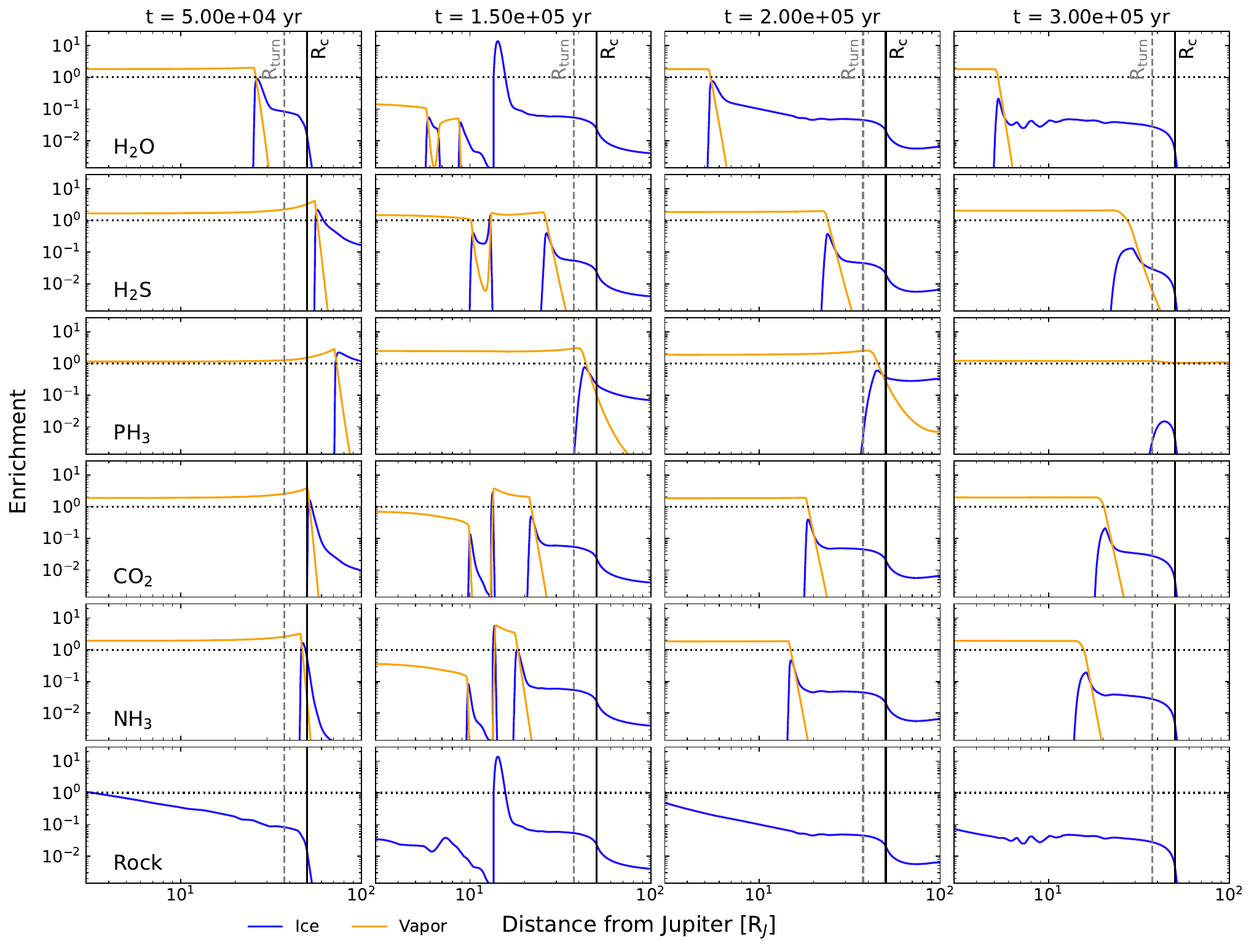}
    \caption{Same as Fig.~\ref{fig:panel_slow_acc}, but for the rapidly depleting model.}
    \label{fig:panel_rapid_acc}
\end{figure*}

Assuming the same fiducial CPD composition, Fig.~\ref{fig:panel_rapid_acc} shows the temporal evolution of volatile enrichment in the rapidly depleting CPD scenario, in which the disk dissipates within $\sim$300~kyr.

Overall, the pure condensates of all volatile species are strongly depleted beyond their respective icelines, by factors of $\sim$10--100 relative to their initial abundances. Even at the icelines, the abundance peaks remain below their initial values, with depletions of approximately $\sim$2--10. The enrichment pattern nevertheless depends on the location of each iceline relative to \rt. At 50~kyr, all icelines except that of H$_2$O lie beyond \rt, producing enrichment profiles similar to those obtained in the slowly depleting CPD. As the disk cools, however, all icelines migrate inside \rt by 300~kyr, eliminating the reservoir of solids beyond \rc and leaving no source of inward-drifting condensates to replenish the outer disk.

A notable exception occurs during a brief interval of approximately 20~kyr centered at 150~kyr, when the abundance of solids increases by up to an order of magnitude between 10 and 15~\rj. This transient enrichment results from the formation of a shadowed region centered near 10~\rj. As shown in Fig.~\ref{fig:thermo-cond}, temperatures within this region decrease by up to $\sim$100~K, allowing H$_2$O, H$_2$S, CO$_2$, and NH$_3$ to condense inside a zone otherwise dominated by their vapor phase. The associated temperature drop also produces a local pressure maximum, increasing the pressure by a factor of $\sim$2 relative to the surrounding disk. This pressure bump acts as a dust trap, causing dust and pebbles to drift toward the pressure maximum and accumulate locally \citep{birnstiel2024}. The shadowed region evolves rapidly between 140 and 160~kyr, with its outer edge migrating from 15 to 10~\rj.

\begin{figure*}
    \centering
    \includegraphics[width=1\linewidth]{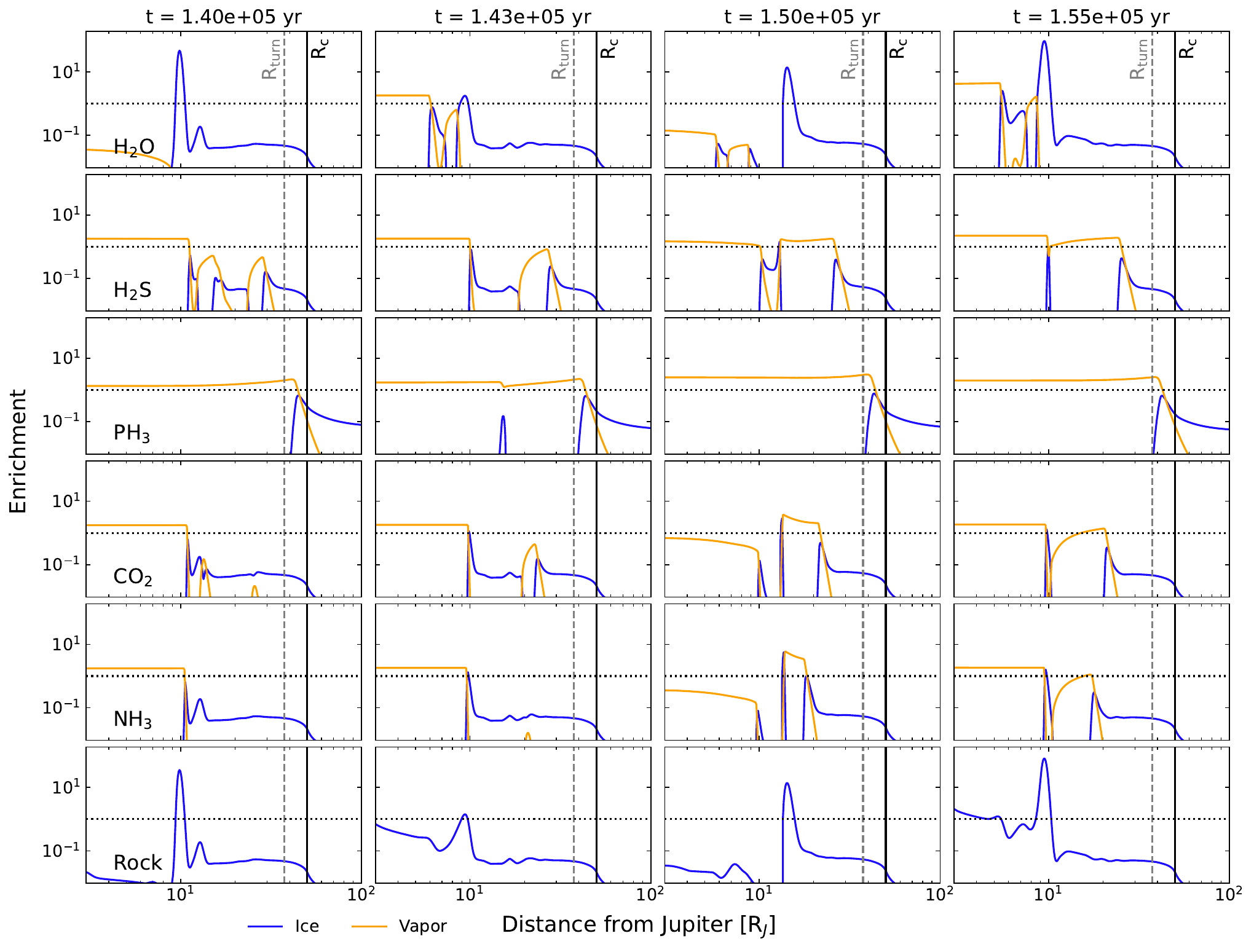}
    \caption{Same as Fig.~\ref{fig:panel_rapid_acc}, but at 140, 143, 150, and 155~kyr, illustrating the evolution of the transient dust trap. The selected epochs span the full range of its radial location (10--15~\rj) and efficiency, producing abundance enhancements from $\sim$2 to $\sim$100 times the initial volatile abundances.}
    \label{fig:zoom-rapid}
\end{figure*}

The shadowed region evolves rapidly between 140 and 160~kyr. Figure~\ref{fig:zoom-rapid} provides a temporal zoom of this interval, with snapshots at 140, 143, 150, and 155~kyr illustrating the extrema in the location and efficiency of the associated dust trap. The outer edge of the shadow migrates between 15 and 10~\rj. However, because the shadow is generated by the transition between the optically thick inner disk and the optically thin outer disk, its evolution is not monotonic. Instead, it oscillates in response to changes in the disk opacity regime (see \citealp{schneeberger2025}). Consequently, the efficiency of the dust trap varies substantially over this period, causing the water and rock abundance enhancements to fluctuate from factors of $\sim$2 up to $\sim$100 above their initial abundances at radial distances of 10--15~\rj.

\subsection{Streaming Instability in the dust trap}
\label{sec:si}
\rev{The substantial local enhancement of the solid abundance within the dust trap may provide favorable conditions for strong particle clumping via the streaming instability. To assess this possibility, we adopt the  empirical criterion derived from the vertically stratified hydrodynamic 
simulations of \citet{li2021}:}

\begin{equation}
    Z > Z_{\mathrm{crit}} \simeq 
    \epsilon_{\mathrm{crit}}(\mathrm{St}_1)
    \sqrt{\left(\frac{\Pi}{5}\right)^2 
    + \frac{\alpha}{\alpha + \mathrm{St}_1}},
\end{equation}

\noindent \rev{where $Z = f_m \Sigma_{\mathrm{s}}/\Sigma_{\mathrm{g}}$ is the large grain to gas surface density ratio, $\mathrm{St}_1$ is the Stokes number of the large-grain population in the two-population model (Sec.~\ref{sec:two_pop}), and $\Pi$ is the dimensionless radial pressure gradient parameter \citep{nakagawa1986,li2021}, defined as}

\begin{equation}
    \Pi = -\frac{1}{2}\frac{C_\mathrm{s}}{v_\mathrm{K}}\gamma.
\end{equation}

\noindent \rev{Here, $\gamma = \partial\ln P/\partial\ln r$ is the logarithmic radial gradient of the gas pressure at the disk midplane, $C_\mathrm{s}$ is the sound speed, and $v_\mathrm{K}$ is the Keplerian velocity. We assume that the dimensionless vertical turbulent diffusivity entering the streaming instability criterion is equal to the turbulent viscosity parameter $\alpha$ adopted in our CPD model. The quantity $\epsilon_{\mathrm{crit}}$ denotes the critical midplane solid-to-gas volume density ratio, $\rho_{\mathrm{s},0}/\rho_{\mathrm{g},0}$, required for strong particle clumping via the streaming instability. Its dependence on the Stokes number is described by a piecewise quadratic fit to the simulation results of \citet{li2021}:}

\begin{equation}
    \log_{10}\epsilon_{\mathrm{crit}} \simeq A\left(\log_{10}\mathrm{St}_1\right)^2 + B\log_{10}\mathrm{St}_1 + C,
    \label{eq:si_fit}
\end{equation}

\noindent with the fitting coefficients given by\\

\begin{equation}
    \begin{cases}
        A = 0,\ B = 0,\ C = \log_{10}(2.5), & \mathrm{St}_1 < 0.015, \\
        A = 0.48,\ B = 0.87,\ C = -0.11, & \mathrm{St}_1 \geq 0.015.
    \end{cases}
    \label{eq:si_coef}
\end{equation}

\rev{Since the streaming instability criterion of \citet{li2021} was derived from simulations considering a single particle size, we follow the approach of \citet{ercolano2017}, who also adopted a two-population dust model. We use $\mathrm{St}_1$ as the characteristic Stokes number in the above criterion, given that most of the solid mass resides in the large-grain population. This prescription 
provides an approximate assessment of the conditions required for strong particle clumping in a disk containing a distribution of particle sizes.} 

\begin{figure*}[h]
\centering
\includegraphics[width=1\linewidth]{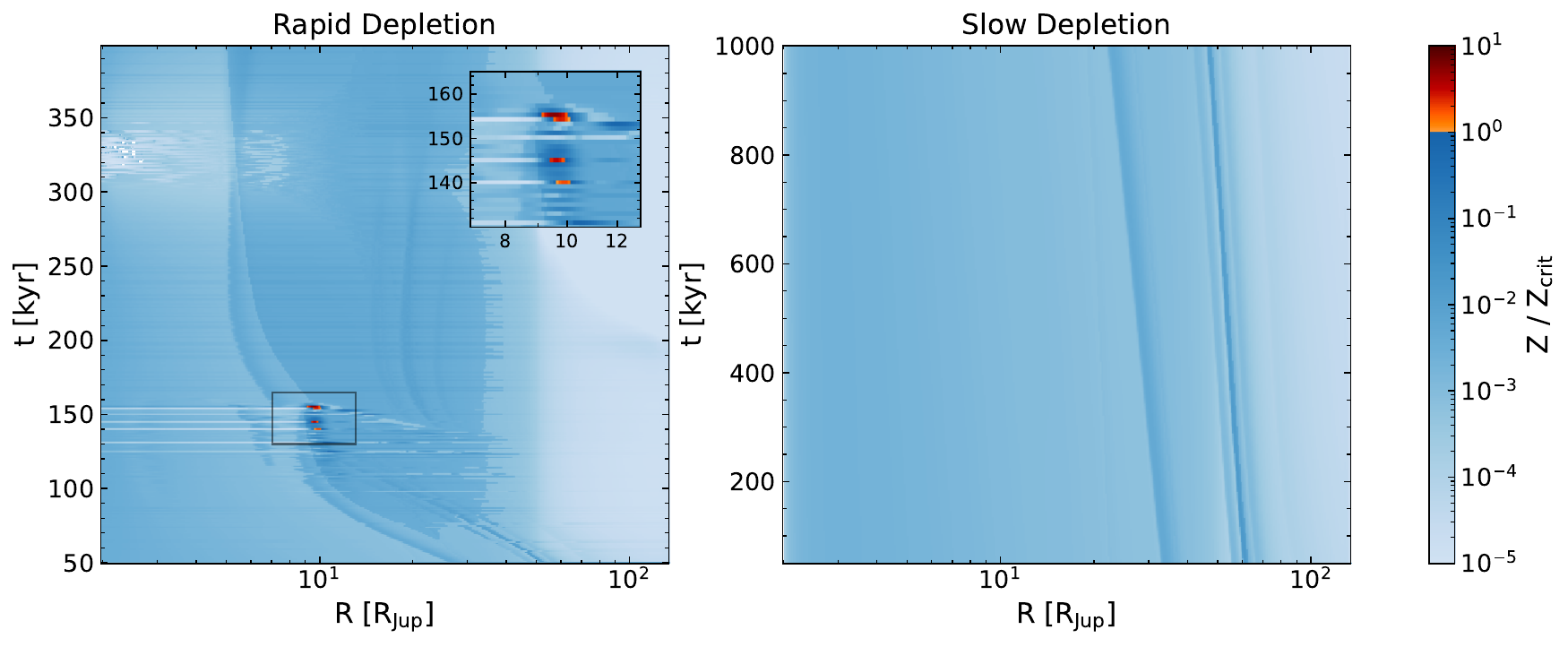}
\caption{\rev{Radial and temporal evolution of the ratio $Z/Z_\mathrm{crit}$ in the rapidly (left panel) and slowly (right panel) depleting models. Red regions indicate where the streaming instability criterion is satisfied ($Z/Z_\mathrm{crit} > 1$), while blue regions indicate where the criterion is not met. In the left panel, the upper-right inset shows a zoomed-in view of the region where the criterion is met, highlighted a the box.}}
\label{fig:si-noms}
\end{figure*}

\rev{Figure~\ref{fig:si-noms} shows the radial and temporal evolution of the ratio $Z/Z_\mathrm{crit}$, with regions satisfying the streaming instability criterion highlighted in red. In the slowly depleting model, the criterion is never satisfied throughout the simulation. In contrast, in the rapidly depleting model, the criterion is satisfied only within the dust trap generated by pressure maxima in the cold-trap, centered at approximately 10~\rj and 150~kyr.}

\rev{For the fiducial initial abundances listed in Table~\ref{tab:abundances}, the local enhancements in the solid-to-gas mass ratio at the icelines, when dust trap is not present, are insufficient to trigger the streaming instability in either model.}

\subsection{Sensitivity to disk parameters}

\rev{To assess the robustness of our results, we investigated the sensitivity of the CPD model to the turbulent viscosity parameter, $\alpha$, and the initial disk composition. These tests examine how variations in turbulent transport and the initial volatile inventory affect the thermal and compositional evolution of the CPD, the formation of local solid enhancements, and the conditions required for strong particle clumping via the streaming instability.}

\paragraph{$\alpha$ parameter.} 
\label{sec:alpha}

We explored values of the turbulence parameter $\alpha$ between $10^{-4}$ and $10^{-2}$ to account for uncertainties in the viscous regime of the CPD, in both the slowly and rapidly depleting scenarios, assuming the fiducial CPD composition. In both cases, varying $\alpha$ modifies the thermal and structural properties of the disk by changing its surface density and temperature. Increasing $\alpha$ leads to a lower surface density and a cooler disk. However, the consequences for volatile behavior differ markedly between the two depletion regimes.

In the rapidly depleting scenario, the disk undergoes a transition at $\sim$100~kyr from a viscous heating–dominated regime to a regime dominated by irradiation from Jupiter. During the viscous-heating phase, increasing $\alpha$ reduces both the surface density and the temperature, causing the icelines to move closer to Jupiter as the disk cools. Once irradiation dominates, increasing $\alpha$ still reduces the surface density and thus the midplane pressure, while the temperature remains controlled by irradiation and therefore nearly independent of viscosity and $\alpha$. The resulting pressure decrease lowers the vaporization temperatures of volatile species and shifts their icelines outward. In the most extreme case, for $\alpha = 10^{-2}$, the vaporization temperature of PH$_3$ falls below the minimum CPD temperature of 40~K, implying that PH$_3$ remains entirely in the vapor phase. In the slowly depleting scenario, viscous heating dominates the energy budget throughout the simulated epochs. As a result, increasing $\alpha$ systematically produces a cooler disk and shifts the icelines inward toward Jupiter. 

\begin{figure*}[h]
    \centering
    \includegraphics[width=1\linewidth]{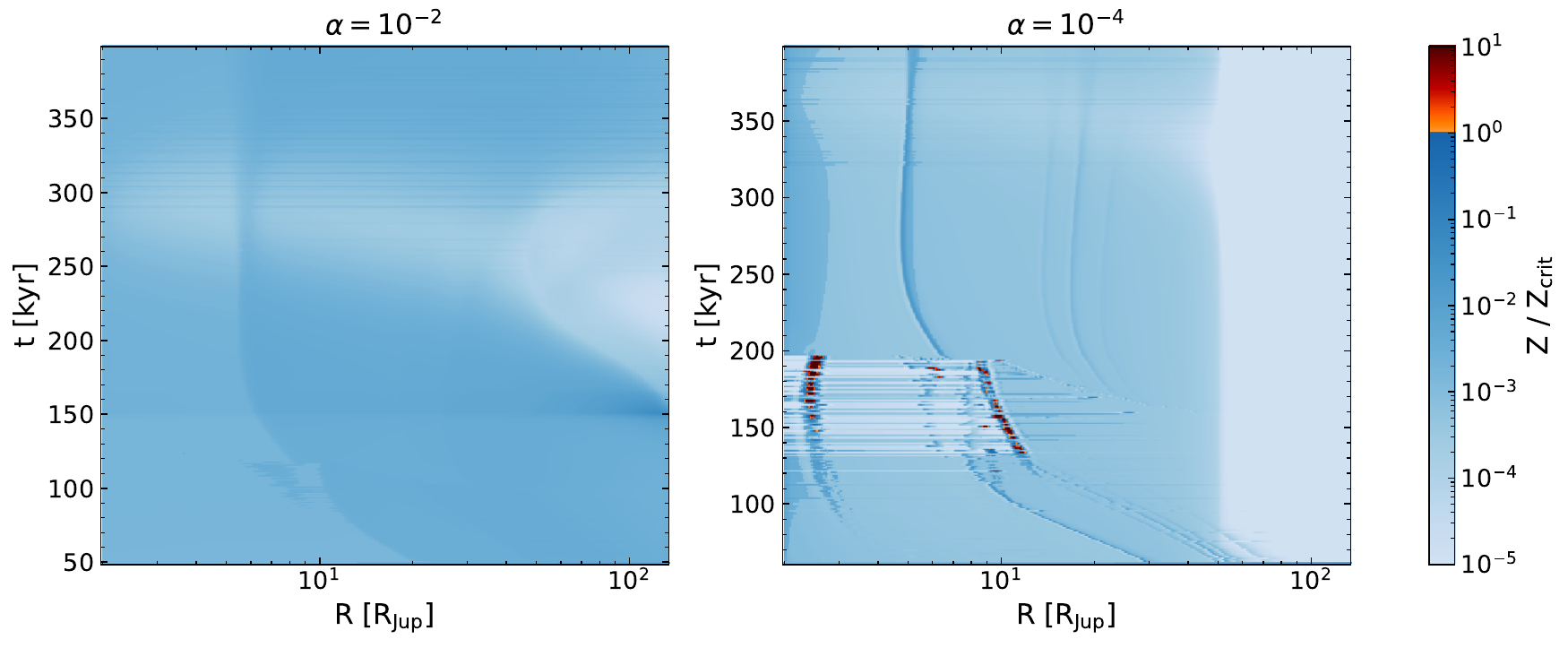}
    \caption{\rev{Same as Fig. \ref{fig:si-noms} but for the rapidly cases with $\alpha$ parameters of $10^{-2}$ (left panel) and $10^{-4}$ (right panel).}}
    \label{fig:si-alpha}
\end{figure*}

Finally, variations in $\alpha$ strongly affect both the efficiency of volatile abundance peak at the icelines and the development of CPD self-shadowing. The magnitude of the abundance peak at the icelines is set by the competition between the inward flux of ice supplied the drifting solids that vaporize when they cross the iceline, and its removal by turbulent diffusion \citep{cuzzi2004,ciesla2006}. Consequently, as $\alpha$ increases and turbulent diffusion becomes more efficient, it smooths the abundance gradients and reduce the buildup of condensates at the icelines and the cold-trap. In the limiting case of $\alpha = 10^{-2}$, diffusion is sufficiently strong to suppress any significant enrichment. At the same time, increasing $\alpha$ lowers the disk surface density, inhibiting the formation of an extended and persistent self-shadowed region. Conversely, for a given epoch, lower values of $\alpha$ produce a denser disk in which self-shadowing extends farther and persists longer, thereby increasing the efficiency of the cold-trap mechanism and enhancing volatile enrichment at the icelines. \rev{Figure~\ref{fig:si-alpha} shows the radial and temporal evolution of the ratio $Z/Z_{\mathrm{crit}}$ in the rapidly depleting CPD for $\alpha = 10^{-2}$ and $\alpha = 10^{-4}$. In the high-viscosity model, enhanced turbulent diffusion limits the local accumulation of solids, while stronger vertical turbulent mixing raises the threshold for strong particle clumping. Consequently, the streaming instability criterion is never satisfied. Conversely, in the low-viscosity model, reduced turbulent diffusion promotes the accumulation of solids within the shadow-induced dust trap, extending the time interval over which the streaming instability criterion is intermittently satisfied from a few kyr in the nominal model to approximately 50~kyr. An additional region favorable to the streaming instability emerges near the inner boundary of the CPD, at $\sim 2.5$~\rj, between 150 and 200~kyr. This region is associated with a local pressure maximum generated by the opacity transition accompanying the vaporization of organic matter at 425~K. Reduced turbulent diffusion favors the accumulation of solids at this pressure maximum, allowing the streaming instability criterion to be intermittently satisfied over a comparable time interval.}

\paragraph{Initial composition}
\label{sec:variation}

\rev{To assess the sensitivity of our results to the assumed initial CPD composition, we adopt a uniform metallicity enhancement of three times the protosolar value, consistent with the range of elemental enrichments measured in Jupiter's atmosphere \citep{mahaffy_noble_2000,wong_updated_2004,alibert_formation_2018,li2023}. This modification does not substantially alter the radial and temporal enrichment patterns of the volatile species, relative to their respective initial abundances, in either the slowly or rapidly depleting disk models. However, the higher initial solid-to-gas ratio increases the disk opacity, resulting in higher midplane temperatures and shifting the icelines outward by $\sim$1--2~\rj compared to the nominal models \citep{schneeberger2025}. The enhanced opacity also prolongs the lifetime of the shadow-induced cold trap in the rapidly depleting model from $\sim$20 to $\sim$30~kyr.}

\rev{Although the relative volatile enrichments remain largely unaffected, the higher absolute solid-to-gas ratio provides more favorable conditions for strong particle clumping via the streaming instability. The criterion is consequently satisfied over a wider range of radial distances, including in the vicinity of the icelines and within the shadow-induced dust trap.}

\section{Discussion} 
\label{sec:discussion}

\rev{Our model shows that, in a gas-starved CPD where the material supplied by the PSN does not undergo significant chemical reprocessing, only the slowly depleting disk produces abundance peaks at the volatile icelines exceeding the initial abundances, with enrichment factors of up to two. Although local abundance maxima also develop at the icelines in the rapidly depleting model, they remain below the initial abundances. However, the rapidly depleting disk gives rise to a dust trap associated with a local pressure maximum generated by a shadowed region centered at $\sim$10~\rj, where temperatures are up to 100~K lower than in the surrounding disk. The resulting accumulation of solids locally enhances their abundance by up to two orders of magnitude relative to their initial values.}

\rev{Within this dust trap, the solid-to-gas surface density ratio becomes sufficiently high to satisfy the streaming instability criterion of \citet{li2021}. In the rapidly depleting scenario, the criterion is intermittently satisfied over a time interval of only a few~kyr in the nominal model, extending to $\sim$50~kyr in the low-viscosity model. The latter also exhibits a second region favorable to the streaming instability near the inner boundary of the CPD, associated with the opacity transition accompanying the vaporization of organic matter. For the fiducial protosolar composition, the accumulation of volatile condensates at the icelines alone remains insufficient to satisfy the streaming instability criterion. However, a threefold enhancement of the initial metallicity allows this criterion to be satisfied over a broader range of radial distances, including in the vicinity of the icelines.}

\rev{In the nominal slowly depleting model, the absence of dust traps and the limited accumulation of solids at the icelines imply that additional mechanisms of solid enrichment are required to reach the streaming instability threshold. \citet{drazkowska2018} and \citet{batygin2020} showed that the accumulation of dust grains and pebbles in the outer regions of the CPD, driven by meridional gas circulation within the planet's Hill sphere, could locally increase the solid-to-gas ratio sufficiently to promote satellitesimal formation via the streaming instability. Another potential source of solids is the capture of planetesimals entering the CPD. Captured planetesimals may directly become satellitesimals following orbital circularization, whereas those undergoing partial or complete ablation during their passage through the accretion shock surrounding the CPD may supply additional solid material. The latter mechanism could increase the local solid-to-gas ratio and thereby provide favorable conditions for satellitesimal formation via the streaming 
instability \citep{ronnet2018,ronnet2020}.}

\rev{In both the slowly and rapidly depleting disk scenarios, our model predicts a region dominated by dry solids interior to the water iceline and a water-rich region extending from  the water iceline to $R_\mathrm{c}$, where water ice accounts for up to $\sim$50\% of the solid mass. Within the latter region, CO$_2$ and NH$_3$ ices collectively account for $\sim$7\% of the solid mass in the slowly depleting model and $\sim$15\% in the rapidly depleting model. Beyond $R_\mathrm{c}$, the solid-to-gas ratio decreases by a factor of $\sim$3 in the slowly depleting model and by a factor of $\sim$6--12 in the rapidly depleting model. In the slowly depleting case, rock and water ice account for only a few percent of the solid mass in the outer disk, where solids consist predominantly of pure condensates of CO$_2$, H$_2$S, NH$_3$, and PH$_3$. In the rapidly depleting case, these condensates dominate the solid inventory beyond $R_\mathrm{c}$ until $\sim$90~kyr, after which rock and water ice together account for 70--80\% of the small solid mass remaining in this region. If the Galilean moons formed in situ, both the depletion of solids and the predominance of highly volatile condensates beyond $R_\mathrm{c}$ favor the accretion of most of their mass interior to this radius.}

\rev{Assuming formation interior to $R_\mathrm{c}$, Europa, Ganymede, and Callisto could have incorporated substantial amounts of CO$_2$ and NH$_3$ ices, collectively accounting for 7--15\% of their building blocks by mass, depending on the disk depletion scenario. Constraints on the bulk inventories of carbon- and nitrogen-bearing species in these moons could therefore, in principle, help discriminate between the two scenarios. However, reconstructing their primordial volatile inventories remains challenging because post-accretion processes, including devolatilization \citep{bierson2020,bennacer2026}, aqueous alteration, and chemical reprocessing during open-ocean phases \citep{amslermoulanier2025a}, may have substantially modified both the abundances and chemical speciation of the initially accreted volatiles.}

\rev{While our model naturally produces dry building blocks consistent with Io's composition interior to the water iceline, and water-rich building blocks consistent with those of Ganymede and Callisto exterior to it, it does not directly produce pebbles with the intermediate water mass fraction of $\sim$8\% inferred for Europa \citep{Sch04}. The rapidly depleting scenario nevertheless offers a possible pathway to reconcile Europa's water inventory with its formation in situ. The shadow-induced cold trap develops at $\sim$10~\rj, close to Europa's present-day orbital distance of 9.4~\rj, and concentrates solids with water mass fractions of $\sim$50--60\%. Assuming negligible post-accretion water loss, a growing Europa that accreted most of its mass from dry solids and only $\sim$13--16\% from water-rich solids during the lifetime of the cold trap could reproduce its inferred water content. This scenario remains speculative, however, because the accretion and orbital evolution of growing satellites in the presence of the transient cold trap are not explicitly modeled 
in this study.}
 
\rev{Alternatively, several mechanisms could account for Europa's intermediate water content through accretion in the vicinity of the water iceline. Within a pebble-accretion framework, \citet{ronnet2017} showed that Europa's inferred water content can be reproduced by accounting for the endothermic nature of water-ice sublimation. Sublimation cools the surfaces of inward-drifting pebbles, thereby reducing the rate of ice loss and allowing water ice to survive interior to the iceline. The competition between radial drift and sublimation thus establishes an extended transition region in which the water mass fraction of pebbles progressively decreases toward Jupiter. Accretion within this partially ice-depleted region could therefore naturally account for Europa's intermediate water content.}

Another possibility is that the water mass fractions of the Galilean satellites could be reproduced by coupling the evolution of the water iceline to the planetesimal-capture scenario. In this picture, captured planetesimals act as the seeds from which the moons grow, while Jupiter's strong magnetic field opens an inner disk cavity that captures Io, Europa, and Ganymede into a chain of 2:1 mean-motion resonances \citep{shibaike2019}. As the moons grow, the water iceline migrates progressively inward, eventually reaching Europa's orbital distance. Because of the slow inward migration of the water iceline, water is delivered only late in Europa's formation, so that the moon accretes only a small fraction of water.

Finally, our model could be coupled to the scenario in which the building blocks of the Galilean moons formed from phyllosilicates, a class of hydrated minerals \citep{mousis2023}. In this framework, Io accreted from dry, dehydrated silicates, Europa from phyllosilicates, and Ganymede and Callisto from a mixture of phyllosilicates and water ice. Because phyllosilicates can contain up to $\sim$13 wt\% water \citep{bezacier2010}, comparable to Europa's inferred water mass fraction, they naturally account for its intermediate composition. This interpretation is supported by the study of \citet{bennacer2026}, who modeled the formation and early thermal evolution of Io and Europa assuming both moons accreted hydrous silicates. They showed that atmospheric escape, even under Jupiter's enhanced early luminosity, cannot remove enough water to desiccate Io, implying that it must have accreted essentially dry material. Europa, in contrast, retains the water bound within its building blocks, consistent with a phyllosilicate origin. This contrasts with the scenario proposed by \citet{bierson2020}, in which the moons' water mass fraction gradient arises from hydrodynamic escape of initially water-rich atmospheres, provided the accretion timescale exceeded $\sim$0.3 Myr. Thus, although our model does not explicitly reproduce Europa's intermediate water mass fraction, it is compatible with alternative formation pathways that were beyond the scope of this study.

\rev{A first limitation of our approach lies in the one-way coupling between solid evolution and the thermal structure of the CPD. The disk opacity is computed using a spatially uniform and time-independent dust enrichment factor $\chi$ for each simulation. Consequently, the local variations in solid abundance predicted by the two-population model do not feed back into the disk opacity, the geometry of the 
photosurface, or the resulting location and extent of the shadowed region. This approximation is particularly relevant to the shadow-induced dust trap, where the solid surface density increases by up to two orders of magnitude. The magnitude of this feedback may nevertheless be mitigated by the size distribution of the trapped solids. In our two-population model, pebbles account for 75--97\% of the solid mass, depending on the prevailing growth regime. Because pebbles generally have a much lower opacity per unit mass than micron-sized grains, the local increase in opacity is expected to be smaller than the corresponding increase in solid surface density.}

\rev{Furthermore, vertical settling concentrates pebbles toward the disk midplane, potentially limiting their contribution to the optical depth of the upper disk layers and, hence, to the geometry of the photosurface that governs self-shadowing. The concomitant accumulation of small grains could nevertheless increase the local opacity, with two potentially competing effects. On the one hand, higher opacities reduce the efficiency of radiative cooling, favoring the persistence of the optically thick inner disk responsible for casting the shadow. Indeed, in our simulations with a threefold enhancement of the initial metallicity, which increases the opacity throughout the CPD, the lifetime of the cold trap increases from $\sim$20 to $\sim$30~kyr in the rapidly depleting scenario (see also \citealt{schneeberger2025}). On the other hand, a local increase in opacity within the dust trap could raise the altitude of the photosurface, potentially exposing the shadowed region to direct planetary irradiation. The resulting heating could weaken the local pressure maximum or alter its radial location, thereby modifying the efficiency of particle trapping. The net outcome of these competing effects cannot be reliably assessed without a self-consistent, two-way coupling between solid evolution and radiative transfer. The predicted strength and lifetime of the shadow-induced dust trap should therefore be regarded as first-order estimates. Incorporating this feedback, together with the effect of size-dependent vertical dust settling on the disk optical depth, is left to future work.}

\rev{A second} major limitation of our approach is that the model considers only the vaporization and condensation of volatile species, neglecting both gas-phase and gas-grain chemistry \citep{mousis2002,mousis2004,alibert_formation_2007,mousis06,oberg2023}. Earlier studies showed that the conversion of N$_2$ into NH$_3$ and of CO into more reduced carbon-bearing species is kinetically inhibited in the CPD \citep{mousis2002,alibert2005,alibert_formation_2007}. Moreover, although heterogeneous reactions such as Fischer-Tropsch catalysis can efficiently convert CO into CH$_4$ in the hot inner CPD, the resulting methane is advected onto Jupiter long before the disk cools sufficiently for it to be incorporated into icy grains. Consequently, heterogeneous chemistry is not expected to significantly modify the composition of satellitesimals in an evolving CPD \citep{mousis06}. More recent models that include stellar irradiation predict efficient photodissociation of NH$_3$ and reformation of N$_2$ in optically thin disks \citep{oberg2023}. While this process could, in principle, reduce the amount of nitrogen incorporated into solids, the newly formed N$_2$ may likewise be transported inward and accreted onto Jupiter before the disk cools enough for it to condense or become trapped in icy grains. Consequently, the net effect of irradiation-driven nitrogen chemistry on the composition of satellitesimals remains uncertain and requires a self-consistent treatment coupling chemistry with the dynamical evolution of the CPD. Such effects are beyond the scope of the present study.

A final important caveat concerns the treatment of infalling material. Throughout this study, we assume that the volatile composition of the gas and solids delivered from the protosolar nebula is preserved upon entering the CPD. However, if accretion shocks were to largely reset the molecular composition of the infalling material, oxygen, carbon, and nitrogen would be redistributed primarily into H$_2$O, CO$_2$, and N$_2$ under CPD conditions \citep{oberg2022a,oberg2023}. The subsequent condensation sequence would therefore differ substantially from that considered here, with H$_2$O and CO$_2$ expected to become the dominant condensed volatile species and other condensates becoming less abundant. Such chemical resetting would modify both the volatile reservoirs available for transport and the enrichment patterns produced at icelines and cold traps. Consequently, the volatile distributions predicted by our nominal model should be regarded as representative only of the limiting case in which the composition of infalling material is largely preserved. Assessing the impact of chemical resetting requires coupling shock chemistry with the subsequent thermochemical evolution of the CPD and is left for future work.

\section{Conclusions}
\label{sec:cls}

We investigated the transport of volatile species in Jupiter's CPD by coupling a volatile advection--diffusion model to a two-dimensional, time-dependent CPD model that includes viscous evolution and irradiation from the young Jupiter. We explored both slowly and rapidly depleting disks, together with variations in the turbulent viscosity parameter and the initial volatile inventory. Our main conclusions are as follows:

\begin{enumerate}

\item \rev{Shadow-induced dust traps favor satellitesimal formation via the streaming instability. In the rapidly depleting CPD, self-shadowing produces a localized temperature decrease of up to $\sim$100~K near 10~\rj\ at around 150~kyr. The associated pressure maximum concentrates solids by up to two orders of magnitude over $\sim$20~kyr. The streaming instability criterion is intermittently satisfied over a few~kyr in the nominal model and up to $\sim$50~kyr in its low-viscosity counterpart.}

\item \rev{Turbulent viscosity and initial metallicity regulate the conditions favorable to the streaming instability. Reduced turbulent diffusion enhances particle trapping and, in the rapidly depleting CPD, favors strong particle clumping near the inner disk boundary at the opacity transition associated with organic matter vaporization. A threefold enhancement of the initial metallicity also enables the streaming instability criterion to be satisfied near volatile icelines.}

\item \rev{Volatile redistribution is governed by the dynamical and thermal evolution of the CPD. The relative locations of the volatile icelines, the turnover radius $R_\mathrm{turn}$, and the centrifugal radius $R_\mathrm{c}$ determine the transport regimes of vapor and solids. Significant iceline enrichments arise where their transport converges.}

\item \rev{Slow disk depletion favors long-lived volatile enrichments at icelines. In the slowly depleting CPD, abundance peaks at icelines located beyond $R_\mathrm{turn}$ reach up to twice their initial abundances. In the rapidly depleting CPD, the exhaustion of the volatile reservoir prevents comparable enrichments from developing.}

\item \rev{The outer CPD becomes strongly depleted in water ice and refractory material. When the water iceline lies interior to $R_\mathrm{turn}$, the solid inventory beyond $R_\mathrm{c}$ becomes depleted in water ice and rock and can be dominated by pure condensates of H$_2$S, PH$_3$, CO$_2$, and NH$_3$. This compositional partitioning, combined with the lower solid-to-gas ratio, favors the formation of the Galilean satellites interior to $R_\mathrm{c}$.}

\item \rev{Volatile redistribution provides constraints on the primordial composition of the Galilean satellites. Our model produces dry building blocks consistent with Io's composition and water-rich solids consistent with those of Ganymede and Callisto. Depending on the disk depletion scenario, CO$_2$ and NH$_3$ ices could account for $\sim$7--15\% of the building blocks of the icy satellites by mass. Europa's intermediate water content could result from the accretion of predominantly dry solids supplemented by water-rich material accumulated within the transient shadow-induced cold trap.}

\end{enumerate}

\begin{acknowledgements}
AS would like to acknowledge that this publication has emanated from research conducted with the financial support of Taighde {\\'E}ireann -- Research Ireland under Grant number 21/PATH-S/9339. Y.B.'s research was conducted as part of the FACOM project (ANR-22-CE49-0005-01 ACT) and benefited from funding provided by the Agence Nationale de la Recherche (ANR) under the 2022 Generic Call for Proposals
\end{acknowledgements} 

\bibliography{CPD}

@ARTICLE{mousis06,
       author = {{Mousis}, O. and {Alibert}, Y. and {Sekine}, Y. and {Sugita}, S. and {Matsui}, T.},
        title = "{The role of Fischer-Tropsch catalysis in Jovian subnebular chemistry}",
      journal = {\aap},
         year = 2006,
        month = dec,
       volume = {459},
       number = {3},
        pages = {965-968},
          doi = {10.1051/0004-6361:20064947},
       adsurl = {https://ui.adsabs.harvard.edu/abs/2006A&A...459..965M}
}

@ARTICLE{ciesla2006,
       author = {{Ciesla}, Fred J. and {Cuzzi}, Jeffrey N.},
        title = "{The evolution of the water distribution in a viscous protoplanetary disk}",
      journal = {\icarus},
         year = 2006,
        month = mar,
       volume = {181},
       number = {1},
        pages = {178-204},
          doi = {10.1016/j.icarus.2005.11.009},
}

@article{cuzzi2004,
  title = {Material Enhancement in Protoplanetary Nebulae by Particle Drift through Evaporation Fronts},
  author = {Cuzzi, J. N. and Zahnle, K. J.},
  year = 2004,
  month = oct,
  journal = {\apj},
  volume = {614},
  number = {1},
  eprint = {astro-ph/0409276},
  pages = {490--496},
  issn = {0004-637X, 1538-4357},
  doi = {10.1086/423611},
  urldate = {2026-02-25},
  archiveprefix = {arXiv}
}

@ARTICLE{Dwyer13,
       author = {{Dwyer}, C.~A. and {Nimmo}, F. and {Ogihara}, M. and {Ida}, S.},
        title = "{The influence of imperfect accretion and radial mixing on ice:rock ratios in the Galilean satellites}",
      journal = {\icarus},
         year = 2013,
        month = jul,
       volume = {225},
       number = {1},
        pages = {390-402},
          doi = {10.1016/j.icarus.2013.03.025},
       adsurl = {https://ui.adsabs.harvard.edu/abs/2013Icar..225..390D}
}

@ARTICLE{Mou24,
       author = {{Mousis}, Olivier and {Schneeberger}, Antoine and {Cavali{\'e}}, Thibault and {Mandt}, Kathleen E. and {Aguichine}, Artyom and {Lunine}, Jonathan I. and {Benest Couzinou}, Tom and {Hue}, Vincent and {Moreno}, Rapha{\"e}l},
        title = "{Insights on the Formation Conditions of Uranus and Neptune from Their Deep Elemental Compositions}",
      journal = {\psj},
         year = 2024,
        month = aug,
       volume = {5},
       number = {8},
          eid = {173},
        pages = {173},
          doi = {10.3847/PSJ/ad58d8},
archivePrefix = {arXiv},
       eprint = {2406.11530},
 primaryClass = {astro-ph.EP},
       adsurl = {https://ui.adsabs.harvard.edu/abs/2024PSJ.....5..173M}
}

@INCOLLECTION{Sch04,
       author = {{Schubert}, G. and {Anderson}, J.~D. and {Spohn}, T. and {McKinnon}, W.~B.},
        title = "{Interior composition, structure and dynamics of the Galilean satellites}",
    booktitle = {Jupiter. The Planet, Satellites and Magnetosphere},
         year = 2004,
       editor = {{Bagenal}, Fran and {Dowling}, Timothy E. and {McKinnon}, William B.},
       volume = {1},
        pages = {281-306},
       adsurl = {https://ui.adsabs.harvard.edu/abs/2004jpsm.book..281S}
}

@ARTICLE{mad21,
       author = {{Madeira}, Gustavo and {Izidoro}, Andr{\'e} and {Giuliatti Winter}, Silvia M.},
        title = "{Building the Galilean moons system via pebble accretion and migration: a primordial resonant chain}",
      journal = {\mnras},
         year = 2021,
        month = jun,
       volume = {504},
       number = {2},
        pages = {1854-1872},
          doi = {10.1093/mnras/stab986},
archivePrefix = {arXiv},
       eprint = {2104.02664},
 primaryClass = {astro-ph.EP},
       adsurl = {https://ui.adsabs.harvard.edu/abs/2021MNRAS.504.1854M}
}

@ARTICLE{Co84,
       author = {{Coradini}, A. and {Magni}, G.},
        title = "{Structure of the satellitary accretion disk of Saturn}",
      journal = {\icarus},
         year = 1984,
        month = sep,
       volume = {59},
       number = {3},
        pages = {376-391},
          doi = {10.1016/0019-1035(84)90108-8},
       adsurl = {https://ui.adsabs.harvard.edu/abs/1984Icar...59..376C}
}

@article{bennacer2026,
  title = {On the {{Divergent Evolution}} of {{Io}} and {{Europa}} as {{Primordial Ocean Worlds}}},
  author = {Bennacer, Yannis and Mousis, Olivier and Hue, Vincent},
  year = 2026,
  month = jan,
  journal = {\apj},
  volume = {997},
  number = {1},
  pages = {70},
  publisher = {IOP},
  issn = {0004-637X},
  doi = {10.3847/1538-4357/ae2ebd},
}

@ARTICLE{Co95,
       author = {{Coradini}, Angioletta and {Federico}, Costanzo and {Forni}, Olivier and {Magni}, Gianfranco},
        title = "{Origin and thermal evolution of icy satellites}",
      journal = {Surveys in Geophysics},
         year = 1995,
        month = jul,
       volume = {16},
       number = {4},
        pages = {533-591},
          doi = {10.1007/BF00665684},
       adsurl = {https://ui.adsabs.harvard.edu/abs/1995SGeo...16..533C}
}

@ARTICLE{szulagyi2022,
       author = {{Szul{\'a}gyi}, J. and {Binkert}, F. and {Surville}, C.},
        title = "{Meridional Circulation of Dust and Gas in the Circumstellar Disk: Delivery of Solids onto the Circumplanetary Region}",
      journal = {\apj},
         year = 2022,
        month = jan,
       volume = {924},
       number = {1},
          eid = {1},
        pages = {1},
          doi = {10.3847/1538-4357/ac32d1},
archivePrefix = {arXiv},
       eprint = {2103.12128},
 primaryClass = {astro-ph.EP},
       adsurl = {https://ui.adsabs.harvard.edu/abs/2022ApJ...924....1S}
}

@article{schneeberger2025,
  title = {Impact of {{Jupiter}}'s {{Heating}} and {{Self-shadowing}} on the {{Jovian Circumplanetary Disk Structure}}},
  author = {Schneeberger, Antoine and Mousis, Olivier},
  year = {2025},
  month = jan,
  journal = {\psj},
  volume = {6},
  number = {1},
  pages = {23},
  publisher = {IOP Publishing},
  issn = {2632-3338},
  doi = {10.3847/PSJ/ad9de1},
  copyright = {Licence Creative Commons Attribution - Pas d'utilisation commerciale - Pas de modification 4.0 International}
}

@article{villenave2022,
       author = {{Villenave}, M. and {Stapelfeldt}, K.~R. and {Duch{\^e}ne}, G. and {M{\'e}nard}, F. and {Lambrechts}, M. and {Sierra}, A. and {Flores}, C. and {Dent}, W.~R.~F. and {Wolff}, S. and {Ribas}, {\'A}. and {Benisty}, M. and {Cuello}, N. and {Pinte}, C.},
        title = "{A Highly Settled Disk around Oph163131}",
      journal = {\apj},
         year = 2022,
        month = may,
       volume = {930},
       number = {1},
          eid = {11},
        pages = {11},
          doi = {10.3847/1538-4357/ac5fae},
archivePrefix = {arXiv},
       eprint = {2204.00640},
 primaryClass = {astro-ph.SR},
       adsurl = {https://ui.adsabs.harvard.edu/abs/2022ApJ...930...11V}
}

@ARTICLE{lynden-bell1974,
       author = {{Lynden-Bell}, D. and {Pringle}, J.~E.},
        title = "{The evolution of viscous discs and the origin of the nebular variables.}",
      journal = {\mnras},
         year = 1974,
        month = sep,
       volume = {168},
        pages = {603-637},
          doi = {10.1093/mnras/168.3.603},
       adsurl = {https://ui.adsabs.harvard.edu/abs/1974MNRAS.168..603L}
}

@ARTICLE{drazkowska2018,
       author = {{Dr{\k{a}}{\.z}kowska}, Joanna and {Szul{\'a}gyi}, Judit},
        title = "{Dust Evolution and Satellitesimal Formation in Circumplanetary Disks}",
      journal = {\apj},
         year = 2018,
        month = oct,
       volume = {866},
       number = {2},
          eid = {142},
        pages = {142},
          doi = {10.3847/1538-4357/aae0fd},
archivePrefix = {arXiv},
       eprint = {1807.02638},
 primaryClass = {astro-ph.EP},
       adsurl = {https://ui.adsabs.harvard.edu/abs/2018ApJ...866..142D}
}

@ARTICLE{aguichine2020,
       author = {{Aguichine}, Artyom and {Mousis}, Olivier and {Devouard}, Bertrand and {Ronnet}, Thomas},
        title = "{Rocklines as Cradles for Refractory Solids in the Protosolar Nebula}",
      journal = {\apj},
         year = 2020,
        month = oct,
       volume = {901},
       number = {2},
          eid = {97},
        pages = {97},
          doi = {10.3847/1538-4357/abaf47},
archivePrefix = {arXiv},
       eprint = {2005.14116},
 primaryClass = {astro-ph.EP},
       adsurl = {https://ui.adsabs.harvard.edu/abs/2020ApJ...901...97A}
}

@article{alibert2005,
  title = {Modeling the {{Jovian}} Subnebula: {{I}}. {{Thermodynamic}} Conditions and Migration of Proto-Satellites},
  shorttitle = {Modeling the {{Jovian}} Subnebula},
  author = {Alibert, Y. and Mousis, O. and Benz, W.},
  year = {2005},
  month = sep,
  journal = {\aap},
  volume = {439},
  number = {3},
  pages = {1205--1213},
  issn = {0004-6361, 1432-0746},
  doi = {10.1051/0004-6361:20052841}
}

@ARTICLE{anderson2021,
       author = {{Anderson}, Sarah E. and {Mousis}, Olivier and {Ronnet}, Thomas},
        title = "{Formation Conditions of Titan's and Enceladus's Building Blocks in Saturn's Circumplanetary Disk}",
      journal = {\psj},
         year = 2021,
        month = apr,
       volume = {2},
       number = {2},
          eid = {50},
        pages = {50},
          doi = {10.3847/PSJ/abe0ba},
archivePrefix = {arXiv},
       eprint = {2102.03230},
 primaryClass = {astro-ph.EP},
       adsurl = {https://ui.adsabs.harvard.edu/abs/2021PSJ.....2...50A}
}

@article{batygin2020,
  title = {Formation of {{Giant Planet Satellites}}},
  author = {Batygin, Konstantin and Morbidelli, Alessandro},
  year = {2020},
  month = may,
  journal = {\apj},
  volume = {894},
  number = {2},
  pages = {143},
  issn = {1538-4357},
  doi = {10.3847/1538-4357/ab8937}
}

@article{canup2002,
  title = {Formation of the {{Galilean Satellites}}: {{Conditions}} of {{Accretion}}},
  shorttitle = {Formation of the {{Galilean Satellites}}},
  author = {Canup, Robin M. and Ward, William R.},
  year = {2002},
  month = dec,
  journal = {\aj},
  volume = {124},
  number = {6},
  pages = {3404--3423},
  issn = {00046256, 15383881},
  doi = {10.1086/344684}
}

@article{canup2006,
  title = {A Common Mass Scaling for Satellite Systems of Gaseous Planets},
  author = {Canup, Robin M. and Ward, William R.},
  year = {2006},
  month = jun,
  journal = {\nat},
  volume = {441},
  number = {7095},
  pages = {834--839},
  issn = {0028-0836, 1476-4687},
  doi = {10.1038/nature04860}
}

@ARTICLE{heller2015,
       author = {{Heller}, Ren{\'e} and {Pudritz}, Ralph},
        title = "{Water Ice Lines and the Formation of Giant Moons around Super-Jovian Planets}",
      journal = {\apj},
         year = 2015,
        month = jun,
       volume = {806},
       number = {2},
          eid = {181},
        pages = {181},
          doi = {10.1088/0004-637X/806/2/181},
archivePrefix = {arXiv},
       eprint = {1410.5802},
 primaryClass = {astro-ph.EP},
       adsurl = {https://ui.adsabs.harvard.edu/abs/2015ApJ...806..181H}
}

@article{li2023,
  title = {{{3D}} Global Simulations of Accretion onto Gap-Opening Planets: Implications for Circumplanetary Disc Structures and Accretion Rates},
  shorttitle = {{{3D}} Global Simulations of Accretion onto Gap-Opening Planets},
  author = {Li, Ya-Ping and Chen, Yi-Xian and Lin, Douglas N C},
  year = {2023},
  month = dec,
  journal = {\mnras},
  volume = {526},
  number = {4},
  pages = {5346--5364},
  issn = {0035-8711},
  doi = {10.1093/mnras/stad3049}
}

@article{lunine1982,
  title = {Formation of the Galilean Satellites in a Gaseous Nebula},
  author = {Lunine, Jonathan I. and Stevenson, David J.},
  year = {1982},
  month = oct,
  journal = {\icarus},
  volume = {52},
  number = {1},
  pages = {14--39},
  issn = {00191035},
  doi = {10.1016/0019-1035(82)90166-X}
}

@ARTICLE{makalkin1995,
       author = {{Makalkin}, A.~B. and {Dorofeeva}, V.~A.},
        title = "{Structure of the protoplanetary accretion disk around the Sun at T Tauri phase. I. Initial data, equations, and methods of modeling.}",
      journal = {Solar System Research},
         year = 1995,
        month = apr,
       volume = {29},
       number = {2},
        pages = {85-104},
       adsurl = {https://ui.adsabs.harvard.edu/abs/1995SoSyR..29...85M}
}

@article{makalkin2014,
  title = {Accretion Disks around {{Jupiter}} and {{Saturn}} at the Stage of Regular Satellite Formation},
  author = {Makalkin, A. B. and Dorofeeva, V. A.},
  year = {2014},
  month = jan,
  journal = {Solar System Research},
  volume = {48},
  number = {1},
  pages = {62--78},
  issn = {0038-0946, 1608-3423},
  doi = {10.1134/S0038094614010067}
}

@article{mordasini2013,
  title = {Luminosity of Young {{Jupiters}} Revisited: {{Massive}} Cores Make Hot Planets},
  shorttitle = {Luminosity of Young {{Jupiters}} Revisited},
  author = {Mordasini, C.},
  year = {2013},
  month = oct,
  journal = {\aap},
  volume = {558},
  pages = {A113},
  issn = {0004-6361, 1432-0746},
  doi = {10.1051/0004-6361/201321617}
}

@article{mousis2002,
  title = {An {{Evolutionary Turbulent Model}} of {{Saturn}}'s {{Subnebula}}: {{Implications}} for the {{Origin}} of the {{Atmosphere}} of {{Titan}}},
  shorttitle = {An {{Evolutionary Turbulent Model}} of {{Saturn}}'s {{Subnebula}}},
  author = {Mousis, O},
  year = {2002},
  month = mar,
  journal = {\icarus},
  volume = {156},
  number = {1},
  pages = {162--175},
  issn = {00191035},
  doi = {10.1006/icar.2001.6782}
}

@article{mousis2004,
  title = {Constraints on the Presence of Volatiles in {{Ganymede}} and {{Callisto}} from an Evolutionary Turbulent Model of the {{Jovian}} Subnebula},
  author = {Mousis, Olivier and Gautier, Daniel},
  year = {2004},
  month = apr,
  journal = {\planss},
  volume = {52},
  number = {5-6},
  pages = {361--370},
  issn = {00320633},
  doi = {10.1016/j.pss.2003.06.004}
}

@article{mousis2023,
  title = {Early {{Stages}} of {{Galilean Moon Formation}} in a {{Water-depleted Environment}}},
  author = {Mousis, Olivier and Schneeberger, A. and Lunine, Jonathan I. and Glein, Christopher R. and Bouquet, Alexis and Vance, Steven D.},
  year = {2023},
  month = feb,
  journal = {\apjl},
  volume = {944},
  number = {2},
  pages = {L37},
  issn = {2041-8205, 2041-8213},
  doi = {10.3847/2041-8213/acb5a4}
}

@ARTICLE{oberg2022a,
       author = {{Oberg}, N. and {Kamp}, I. and {Cazaux}, S. and {Woitke}, P. and {Thi}, W.~F.},
        title = "{Circumplanetary disk ices. I. Ice formation vs. viscous evolution and grain drift}",
      journal = {\aap},
         year = 2022,
        month = nov,
       volume = {667},
          eid = {A95},
        pages = {A95},
          doi = {10.1051/0004-6361/202244092},
archivePrefix = {arXiv},
       eprint = {2208.11053},
 primaryClass = {astro-ph.EP},
       adsurl = {https://ui.adsabs.harvard.edu/abs/2022A&A...667A..95O}
}

@ARTICLE{oberg2023,
       author = {{Oberg}, N. and {Cazaux}, S. and {Kamp}, I. and {Br{\"u}ndl}, T.-M. and {Thi}, W.~F. and {Immerzeel}, C.},
        title = "{Circumplanetary disk ices: II. Composition}",
      journal = {\aap},
         year = 2023,
        month = apr,
       volume = {672},
          eid = {A142},
        pages = {A142},
          doi = {10.1051/0004-6361/202245592},
archivePrefix = {arXiv},
       eprint = {2302.14425},
 primaryClass = {astro-ph.EP},
       adsurl = {https://ui.adsabs.harvard.edu/abs/2023A&A...672A.142O}
}

@article{li2021,
  title = {Thresholds for {{Particle Clumping}} by the {{Streaming Instability}}},
  author = {Li, Rixin and Youdin, Andrew N.},
  year = 2021,
  month = oct,
  journal = {\apj},
  volume = {919},
  pages = {107},
  publisher = {IOP},
  issn = {0004-637X},
  doi = {10.3847/1538-4357/ac0e9f}
}

@article{ercolano2017,
  title = {X-Ray Photoevaporation's Limited Success in the Formation of Planetesimals by the Streaming Instability},
  author = {Ercolano, Barbara and Jennings, Jeff and Rosotti, Giovanni and Birnstiel, Tilman},
  year = 2017,
  month = dec,
  journal = {\mnras},
  volume = {472},
  pages = {4117--4125},
  publisher = {OUP},
  issn = {0035-8711},
  doi = {10.1093/mnras/stx2294}
}

@ARTICLE{ronnet2018,
       author = {{Ronnet}, T. and {Mousis}, O. and {Vernazza}, P. and {Lunine}, J.~I. and {Crida}, A.},
        title = "{Saturn{\textquoteright}s Formation and Early Evolution at the Origin of Jupiter{\textquoteright}s Massive Moons}",
      journal = {\aj},
         year = 2018,
        month = may,
       volume = {155},
       number = {5},
          eid = {224},
        pages = {224},
          doi = {10.3847/1538-3881/aabcc7},
archivePrefix = {arXiv},
       eprint = {1804.02892},
 primaryClass = {astro-ph.EP},
       adsurl = {https://ui.adsabs.harvard.edu/abs/2018AJ....155..224R}
}

@article{ronnet2020,
  title = {Formation of Moon Systems around Giant Planets: {{Capture}} and Ablation of Planetesimals as Foundation for a Pebble Accretion Scenario},
  shorttitle = {Formation of Moon Systems around Giant Planets},
  author = {Ronnet, T. and Johansen, A.},
  year = {2020},
  month = jan,
  journal = {\aap},
  volume = {633},
  pages = {A93},
  issn = {0004-6361, 1432-0746},
  doi = {10.1051/0004-6361/201936804}
}

@article{sasaki2010,
  title = {Origin of the {{Different Architectures}} of the {{Jovian}} and {{Saturnian Satellite Systems}}},
  author = {Sasaki, T. and Stewart, G. R. and Ida, S.},
  year = {2010},
  month = may,
  journal = {\apj},
  volume = {714},
  pages = {1052--1064},
  issn = {0004-637X},
  doi = {10.1088/0004-637X/714/2/1052}
}

@article{shibaike2019,
  title = {The {{Galilean Satellites Formed Slowly}} from {{Pebbles}}},
  author = {Shibaike, Yuhito and Ormel, Chris W. and Ida, Shigeru and Okuzumi, Satoshi and Sasaki, Takanori},
  year = {2019},
  month = nov,
  journal = {\apj},
  volume = {885},
  number = {1},
  pages = {79},
  issn = {1538-4357},
  doi = {10.3847/1538-4357/ab46a7}
}

@article{szulagyi2017,
  title = {Effects of the {{Planetary Temperature}} on the {{Circumplanetary Disk}} and on the {{Gap}}},
  author = {Szul{\'a}gyi, J.},
  year = {2017},
  month = jun,
  journal = {\apj},
  volume = {842},
  number = {2},
  pages = {103},
  issn = {1538-4357},
  doi = {10.3847/1538-4357/aa7515}
}

@article{shakura1973,
  title = {Black Holes in Binary Systems. {{Observational}} Appearance.},
  author = {Shakura, N. I. and Sunyaev, R. A.},
  year = {1973},
  month = jan,
  journal = {\aap},
  volume = {24},
  pages = {337--355},
  issn = {0004-6361}
}

@ARTICLE{aguichine_possible_2022,
       author = {{Aguichine}, Artyom and {Mousis}, Olivier and {Lunine}, Jonathan I.},
        title = "{The Possible Formation of Jupiter from Supersolar Gas}",
      journal = {\psj},
         year = 2022,
        month = jun,
       volume = {3},
       number = {6},
          eid = {141},
        pages = {141},
          doi = {10.3847/PSJ/ac6bf1},
archivePrefix = {arXiv},
       eprint = {2204.14102},
 primaryClass = {astro-ph.EP},
       adsurl = {https://ui.adsabs.harvard.edu/abs/2022PSJ.....3..141A}
}

@article{flaherty_turbulence_2018,
    title = {Turbulence in the {TW} {Hya} {Disk}},
    volume = {856},
    issn = {0004-637X},
    url = {https://dx.doi.org/10.3847/1538-4357/aab615},
    doi = {10.3847/1538-4357/aab615},
    language = {en},
    number = {2},
    urldate = {2025-06-06},
    journal = {\apj},
    author = {Flaherty, Kevin M. and Hughes, A. Meredith and Teague, Richard and Simon, Jacob B. and Andrews, Sean M. and Wilner, David J.},
    month = mar,
    year = {2018},
    note = {Publisher: The American Astronomical Society},
    pages = {117},
}

@ARTICLE{flaherty_measuring_2020,
       author = {{Flaherty}, Kevin and {Hughes}, A. Meredith and {Simon}, Jacob B. and {Qi}, Chunhua and {Bai}, Xue-Ning and {Bulatek}, Alyssa and {Andrews}, Sean M. and {Wilner}, David J. and {K{\'o}sp{\'a}l}, {\'A}gnes},
        title = "{Measuring Turbulent Motion in Planet-forming Disks with ALMA: A Detection around DM Tau and Nondetections around MWC 480 and V4046 Sgr}",
      journal = {\apj},
         year = 2020,
        month = jun,
       volume = {895},
       number = {2},
          eid = {109},
        pages = {109},
          doi = {10.3847/1538-4357/ab8cc5},
}

@ARTICLE{flaherty_evidence_2024,
       author = {{Flaherty}, Kevin and {Hughes}, A. Meredith and {Simon}, Jacob B. and {Reina}, Alicia Smith and {Qi}, Chunhua and {Bai}, Xue-Ning and {Andrews}, Sean M. and {Wilner}, David J. and {K{\'o}sp{\'a}l}, {\'A}gnes},
        title = "{Evidence for non-zero turbulence in the protoplanetary disc around IM Lup}",
      journal = {\mnras},
         year = 2024,
        month = jul,
       volume = {532},
       number = {1},
        pages = {363-380},
          doi = {10.1093/mnras/stae1480},

}

@ARTICLE{tanigawa_accretion_2014,
       author = {{Tanigawa}, Takayuki and {Maruta}, Akito and {Machida}, Masahiro N.},
        title = "{Accretion of Solid Materials onto Circumplanetary Disks from Protoplanetary Disks}",
      journal = {\apj},
         year = 2014,
        month = apr,
       volume = {784},
       number = {2},
          eid = {109},
        pages = {109},
          doi = {10.1088/0004-637X/784/2/109},
}

@article{birnstiel_simple_2012,
    title = {A simple model for the evolution of the dust population in protoplanetary disks},
    volume = {539},
    issn = {0004-6361, 1432-0746},
    url = {http://www.aanda.org/10.1051/0004-6361/201118136},
    doi = {10.1051/0004-6361/201118136},
    urldate = {2022-07-19},
    journal = {\aap},
    author = {Birnstiel, T. and Klahr, H. and Ercolano, B.},
    month = mar,
    year = {2012},
    pages = {A148},
}

@ARTICLE{schneeberger_evolution_2023,
       author = {{Schneeberger}, Antoine and {Mousis}, Olivier and {Aguichine}, Artyom and {Lunine}, Jonathan I.},
        title = "{Evolution of the reservoirs of volatiles in the protosolar nebula}",
      journal = {\aap},
         year = 2023,
        month = feb,
       volume = {670},
          eid = {A28},
        pages = {A28},
          doi = {10.1051/0004-6361/202244670},
}

@article{fray_sublimation_2009,
    title = {Sublimation of ices of astrophysical interest: {A} bibliographic review},
    volume = {57},
    issn = {00320633},
    shorttitle = {Sublimation of ices of astrophysical interest},
    url = {https://linkinghub.elsevier.com/retrieve/pii/S0032063309002736},
    doi = {10.1016/j.pss.2009.09.011},
    language = {en},
    number = {14-15},
    urldate = {2022-07-19},
    journal = {\planss},
    author = {Fray, N. and Schmitt, B.},
    month = dec,
    year = {2009},
    pages = {2053--2080},
}

@article{wagner_new_2011,
    title = {New {Equations} for the {Sublimation} {Pressure} and {Melting} {Pressure} of {H} $_{\textrm{2}}$ {O} {Ice} {Ih}},
    volume = {40},
    issn = {0047-2689, 1529-7845},
    url = {http://aip.scitation.org/doi/10.1063/1.3657937},
    doi = {10.1063/1.3657937},
    language = {en},
    number = {4},
    urldate = {2022-07-19},
    journal = {Journal of Physical and Chemical Reference Data},
    author = {Wagner, Wolfgang and Riethmann, Thomas and Feistel, Rainer and Harvey, Allan H.},
    month = dec,
    year = {2011},
    pages = {043103},
}

@ARTICLE{lodders_relative_2021,
       author = {{Lodders}, Katharina},
        title = "{Relative Atomic Solar System Abundances, Mass Fractions, and Atomic Masses of the Elements and Their Isotopes, Composition of the Solar Photosphere, and Compositions of the Major Chondritic Meteorite Groups}",
      journal = {\ssr},
         year = 2021,
        month = apr,
       volume = {217},
       number = {3},
          eid = {44},
        pages = {44},
          doi = {10.1007/s11214-021-00825-8},

}

@ARTICLE{mousis_determination_2009,
       author = {{Mousis}, Olivier and {Marboeuf}, Ulysse and {Lunine}, Jonathan I. and {Alibert}, Yann and {Fletcher}, Leigh N. and {Orton}, Glenn S. and {Pauzat}, Fran{\c{c}}oise and {Ellinger}, Yves},
        title = "{Determination of the Minimum Masses of Heavy Elements in the Envelopes of Jupiter and Saturn}",
      journal = {\apj},
         year = 2009,
        month = may,
       volume = {696},
       number = {2},
        pages = {1348-1354},
          doi = {10.1088/0004-637X/696/2/1348},
}

@ARTICLE{mahaffy_noble_2000,
       author = {{Mahaffy}, P.~R. and {Niemann}, H.~B. and {Alpert}, A. and {Atreya}, S.~K. and {Demick}, J. and {Donahue}, T.~M. and {Harpold}, D.~N. and {Owen}, T.~C.},
        title = "{Noble gas abundance and isotope ratios in the atmosphere of Jupiter from the Galileo Probe Mass Spectrometer}",
      journal = {\jgr},
         year = 2000,
        month = jun,
       volume = {105},
       number = {E6},
        pages = {15061-15072},
          doi = {10.1029/1999JE001224},
}

@ARTICLE{wong_updated_2004,
       author = {{Wong}, Michael H. and {Mahaffy}, Paul R. and {Atreya}, Sushil K. and {Niemann}, Hasso B. and {Owen}, Tobias C.},
        title = "{Updated Galileo probe mass spectrometer measurements of carbon, oxygen, nitrogen, and sulfur on Jupiter}",
      journal = {\icarus},
         year = 2004,
        month = sep,
       volume = {171},
       number = {1},
        pages = {153-170},
          doi = {10.1016/j.icarus.2004.04.010},
}

@ARTICLE{alibert_formation_2007,
       author = {{Alibert}, Y. and {Mousis}, O.},
        title = "{Formation of Titan in Saturn's subnebula: constraints from Huygens probe measurements}",
      journal = {\aap},
         year = 2007,
        month = apr,
       volume = {465},
       number = {3},
        pages = {1051-1060},
          doi = {10.1051/0004-6361:20066402},
}

@article{alibert_formation_2018,
    title = {The formation of {Jupiter} by hybrid pebble–planetesimal accretion},
    volume = {2},
    issn = {2397-3366},
    url = {http://www.nature.com/articles/s41550-018-0557-2},
    doi = {10.1038/s41550-018-0557-2},
    language = {en},
    number = {11},
    urldate = {2022-10-07},
    journal = {Nature Astronomy},
    author = {Alibert, Yann and Venturini, Julia and Helled, Ravit and Ataiee, Sareh and Burn, Remo and Senecal, Luc and Benz, Willy and Mayer, Lucio and Mordasini, Christoph and Quanz, Sascha P. and Schönbächler, Maria},
    month = nov,
    year = {2018},
    pages = {873--877},
}

@article{leroy2015,
  title = {Inventory of the Volatiles on Comet {{67P}}/{{Churyumov-Gerasimenko}} from {{Rosetta}}/{{ROSINA}}},
  author = {Le Roy, L{\'e}na and Altwegg, Kathrin and Balsiger, Hans and Berthelier, Jean-Jacques and Bieler, Andre and Briois, Christelle and Calmonte, Ursina and Combi, Michael R. and De Keyser, Johan and Dhooghe, Frederik and Fiethe, Bj{\"o}rn and Fuselier, Stephen A. and Gasc, S{\'e}bastien and Gombosi, Tamas I. and H{\"a}ssig, Myrtha and J{\"a}ckel, Annette and Rubin, Martin and Tzou, Chia-Yu},
  year = {2015},
  month = nov,
  journal = {\aap},
  volume = {583},
  pages = {A1},
  issn = {0004-6361, 1432-0746},
  doi = {10.1051/0004-6361/201526450},
  urldate = {2022-07-19},
}

@article{fegley2000,
  title = {Kinetics of Gas-{{Grain Reactions}} in the {{Solar Nebula}}},
  author = {Fegley, Jr., Bruce},
  year = {2000},
  month = apr,
  journal = {\ssr},
  volume = {92},
  pages = {177--200},
  issn = {0038-6308},
  doi = {10.1023/A:1005286910756},
  urldate = {2022-07-19},
}

@ARTICLE{pasek2005,
  author = {{Pasek}, Matthew A. and {Milsom}, John A. and {Ciesla}, Fred J. and {Lauretta}, Dante S. and {Sharp}, Christopher M. and {Lunine}, Jonathan I.},
  title = "{Sulfur chemistry with time-varying oxygen abundance during Solar System formation}",
journal = {\icarus},
    year = 2005,
  month = may,
  volume = {175},
  number = {1},
  pages = {1-14},
    doi = {10.1016/j.icarus.2004.10.012},
}

@article{ronnet2017,
  title = {Pebble {{Accretion}} at the {{Origin}} of {{Water}} in {{Europa}}},
  author = {Ronnet, Thomas and Mousis, Olivier and Vernazza, Pierre},
  year = {2017},
  month = aug,
  journal = {\apj},
  volume = {845},
  pages = {92},
  publisher = {IOP},
  issn = {0004-637X},
  doi = {10.3847/1538-4357/aa80e6},
  urldate = {2024-07-18}
}

@article{bierson2020,
  title = {Explaining the {{Galilean Satellites}}' {{Density Gradient}} by {{Hydrodynamic Escape}}},
  author = {Bierson, Carver J. and Nimmo, Francis},
  year = {2020},
  month = jul,
  journal = {\apj},
  volume = {897},
  pages = {L43},
  publisher = {IOP},
  issn = {0004-637X},
  doi = {10.3847/2041-8213/aba11a},
}

@ARTICLE{birnstiel2024,
       author = {{Birnstiel}, Tilman},
        title = "{Dust Growth and Evolution in Protoplanetary Disks}",
      journal = {\araa},
         year = 2024,
        month = sep,
       volume = {62},
       number = {1},
        pages = {157-202},
          doi = {10.1146/annurev-astro-071221-052705},
}

@article{bezacier2010,
    title = {Elasticity of antigorite, seismic detection of serpentinites, and anisotropy in subduction zones},
    volume = {289},
    issn = {0012821X},
    url = {https://linkinghub.elsevier.com/retrieve/pii/S0012821X09006566},
    doi = {10.1016/j.epsl.2009.11.009},
    language = {en},
    number = {1-2},
    urldate = {2023-07-12},
    journal = {Earth and Planetary Science Letters},
    author = {Bezacier, Lucile and Reynard, Bruno and Bass, Jay D. and Sanchez-Valle, Carmen and Van De Moortèle, Bertrand},
    month = jan,
    year = {2010},
    pages = {198--208},
}

@article{lambrechts2014b,
  title = {Forming the Cores of Giant Planets from the Radial Pebble Flux in Protoplanetary Discs},
  author = {Lambrechts, M. and Johansen, A.},
  year = 2014,
  month = dec,
  journal = {\aap},
  volume = {572},
  pages = {A107},
  publisher = {EDP},
  issn = {0004-6361},
  doi = {10.1051/0004-6361/201424343}
}

@article{ohno2021,
  title = {Jupiter's ``Cold'' Formation in the Protosolar Disk Shadow: {{An}} Explanation for the Planet's Uniformly Enriched Atmosphere},
  shorttitle = {Jupiter's ``Cold'' Formation in the Protosolar Disk Shadow},
  author = {Ohno, Kazumasa and Ueda, Takahiro},
  year = 2021,
  month = jul,
  journal = {\aap},
  volume = {651},
  pages = {L2},
  issn = {0004-6361, 1432-0746},
  doi = {10.1051/0004-6361/202141169},
  copyright = {https://www.edpsciences.org/en/authors/copyright-and-licensing},
  langid = {english}
}

@article{nakagawa1986,
  title = {Settling and Growth of Dust Particles in a Laminar Phase of a Low-Mass Solar Nebula},
  author = {Nakagawa, Yoshitsugu and Sekiya, Minoru and Hayashi, Chushiro},
  year = 1986,
  month = sep,
  journal = {\icarus},
  volume = {67},
  number = {3},
  pages = {375--390},
  issn = {00191035},
  doi = {10.1016/0019-1035(86)90121-1},
  copyright = {https://www.elsevier.com/tdm/userlicense/1.0/},
  langid = {english}
}

@article{amslermoulanier2025a,
  title = {The {{Role}} of {{Ammonia}} in the {{Distribution}} of {{Volatiles}} in the {{Primordial Hydrosphere}} of {{Europa}}},
  author = {Amsler Moulanier, Aliz{\'e}e and Mousis, Olivier and Bouquet, Alexis and Glein, Christopher R.},
  year = 2025,
  month = jan,
  journal = {\psj},
  volume = {6},
  number = {1},
  pages = {1},
  issn = {2632-3338},
  doi = {10.3847/PSJ/ad9925},
  langid = {english}
}

@article{weidenschilling1997,
  title = {The {{Origin}} of {{Comets}} in the {{Solar Nebula}}: {{A Unified Model}}},
  shorttitle = {The {{Origin}} of {{Comets}} in the {{Solar Nebula}}},
  author = {Weidenschilling, S.~J.},
  year = 1997,
  month = jun,
  journal = {\icarus},
  volume = {127},
  number = {2},
  pages = {290--306},
  issn = {00191035},
  doi = {10.1006/icar.1997.5712},
  langid = {english}
}

@article{turrini2019,
  title = {Dust-to-gas {Ratio} {Resurgence} in {Circumstellar} {Disks} {Due} to the {Formation} of {Giant} {Planets}: {The} {Case} of {HD} 163296},
  volume = {877},
  issn = {1538-4357},
  shorttitle = {Dust-to-gas {Ratio} {Resurgence} in {Circumstellar} {Disks} {Due} to the {Formation} of {Giant} {Planets}},
  url = {https://iopscience.iop.org/article/10.3847/1538-4357/ab18f5},
  doi = {10.3847/1538-4357/ab18f5},
  language = {en},
  number = {1},
  urldate = {2022-10-11},
  journal = {\apj},
  author = {Turrini, D. and Marzari, F. and Polychroni, D. and Testi, L.},
  month = may,
  year = {2019},
  pages = {50},
}

@article{debes2017,
  title = {Chasing {{Shadows}}: {{Rotation}} of the {{Azimuthal Asymmetry}} in the {{TW Hya Disk}}},
  shorttitle = {Chasing {{Shadows}}},
  author = {Debes, John H. and Poteet, Charles A. and {Jang-Condell}, Hannah and Gaspar, Andras and Hines, Dean and Kastner, Joel H. and Pueyo, Laurent and Rapson, Valerie and Roberge, Aki and Schneider, Glenn and Weinberger, Alycia J.},
  year = 2017,
  month = feb,
  journal = {\apj},
  volume = {835},
  pages = {205},
  publisher = {IOP},
  issn = {0004-637X},
  doi = {10.3847/1538-4357/835/2/205}
}

@article{debes2023,
       author = {{Debes}, John and {Nealon}, Rebecca and {Alexander}, Richard and {Weinberger}, Alycia J. and {Wolff}, Schuyler Grace and {Hines}, Dean and {Kastner}, Joel and {Jang-Condell}, Hannah and {Pinte}, Christophe and {Plavchan}, Peter and et al.},
        title = "{The Surprising Evolution of the Shadow on the TW Hya Disk}",
      journal = {\apj},
         year = 2023,
        month = may,
       volume = {948},
       number = {1},
          eid = {36},
        pages = {36},
          doi = {10.3847/1538-4357/acbdf1},
}

@article{teague2022,
       author = {{Teague}, Richard and {Bae}, Jaehan and {Benisty}, Myriam and {Andrews}, Sean M. and {Facchini}, Stefano and {Huang}, Jane and {Wilner}, David},
        title = "{Gas and Dust Shadows in the TW Hydrae Disk}",
      journal = {\apj},
         year = 2022,
        month = may,
       volume = {930},
       number = {2},
          eid = {144},
        pages = {144},
          doi = {10.3847/1538-4357/ac67a3},
}

\begin{appendix}

\section{Big grains Stokes numbers}
\label{app:stokes}

\begin{figure*}
    \centering
    \includegraphics[width=\textwidth]{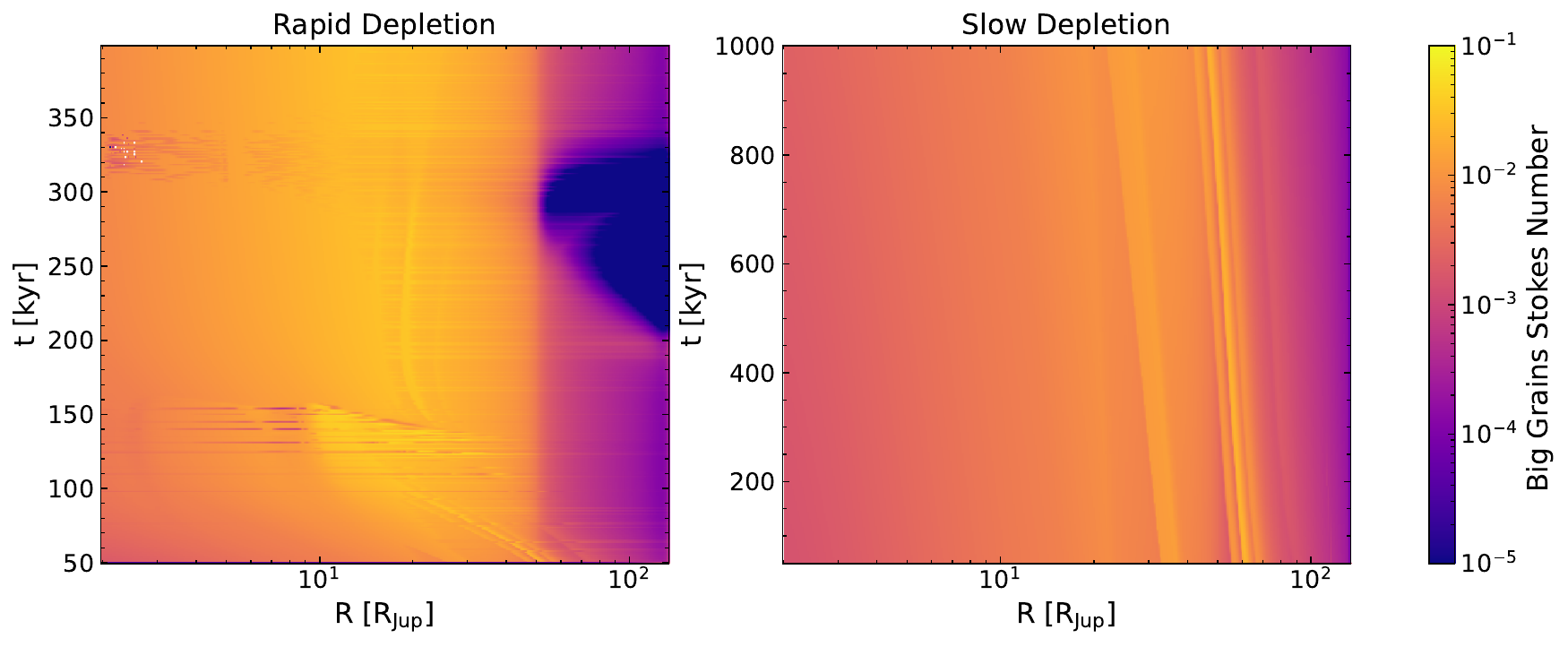}
    \caption{Two-population big grains stokes number as a function of radius and time, in the rapidly (left) and slowly (right) depleting nominal cases.}
    \label{app:stokes-noms}
\end{figure*}

\begin{figure*}
    \centering
    \includegraphics[width=\textwidth]{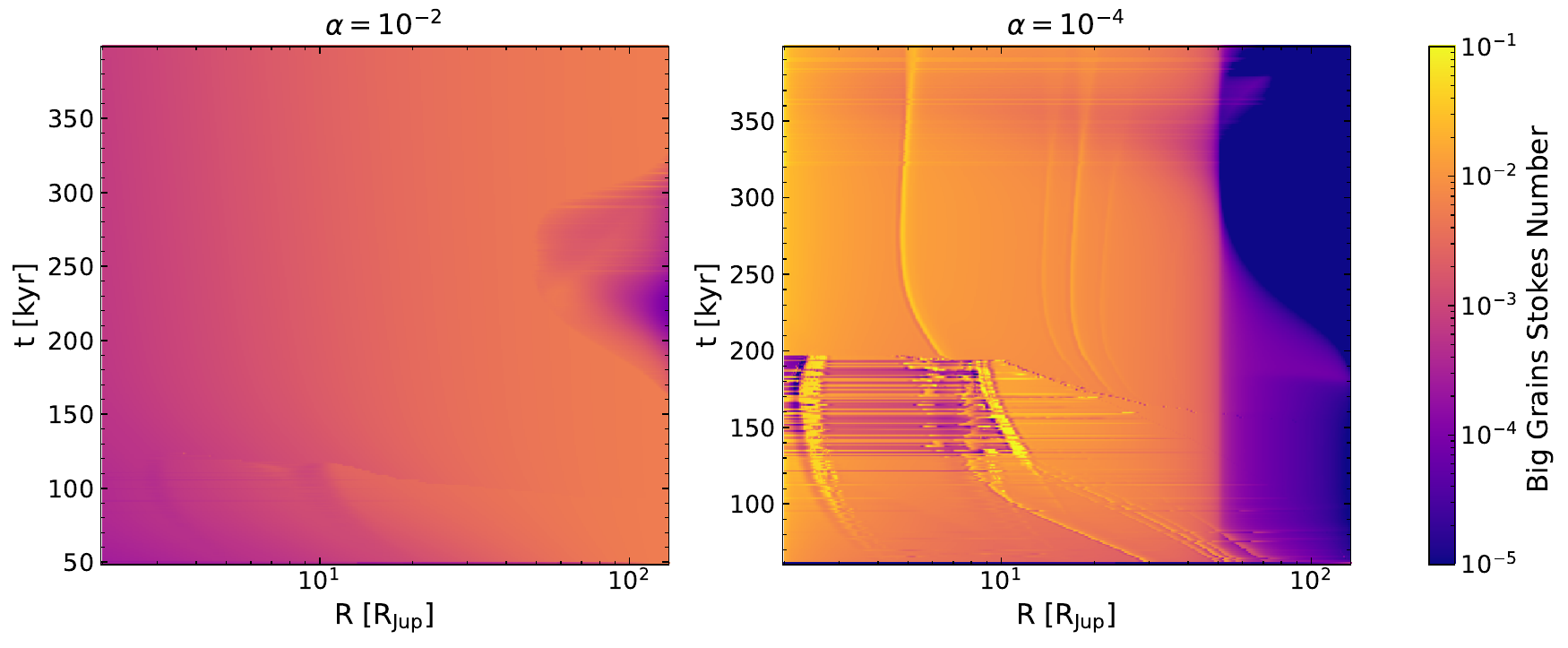}
    \caption{Same as Fig.~\ref{app:stokes-noms}, for the rapidly depleting disk with $\alpha = 10^{-2}$ (left) and $\alpha = 10^{-4}$ (right)}
    \label{app:stokes-alpha}
\end{figure*}

\rev{We report the big grains stokes numbers used in the calculation of the streaming instability criterion. Fig. \ref{app:stokes-noms} present the stokes number of the nominal rapidely and slowly depleting models, while Fig. \ref{app:stokes-alpha} show the stokes number for the models with $\alpha = 10^{-2}$ and $\alpha = 10^{-4}$. }

\section{Dust-to-gas ratios}
\label{app:dtg}

\begin{figure*}
    \centering
    \includegraphics[width=\textwidth]{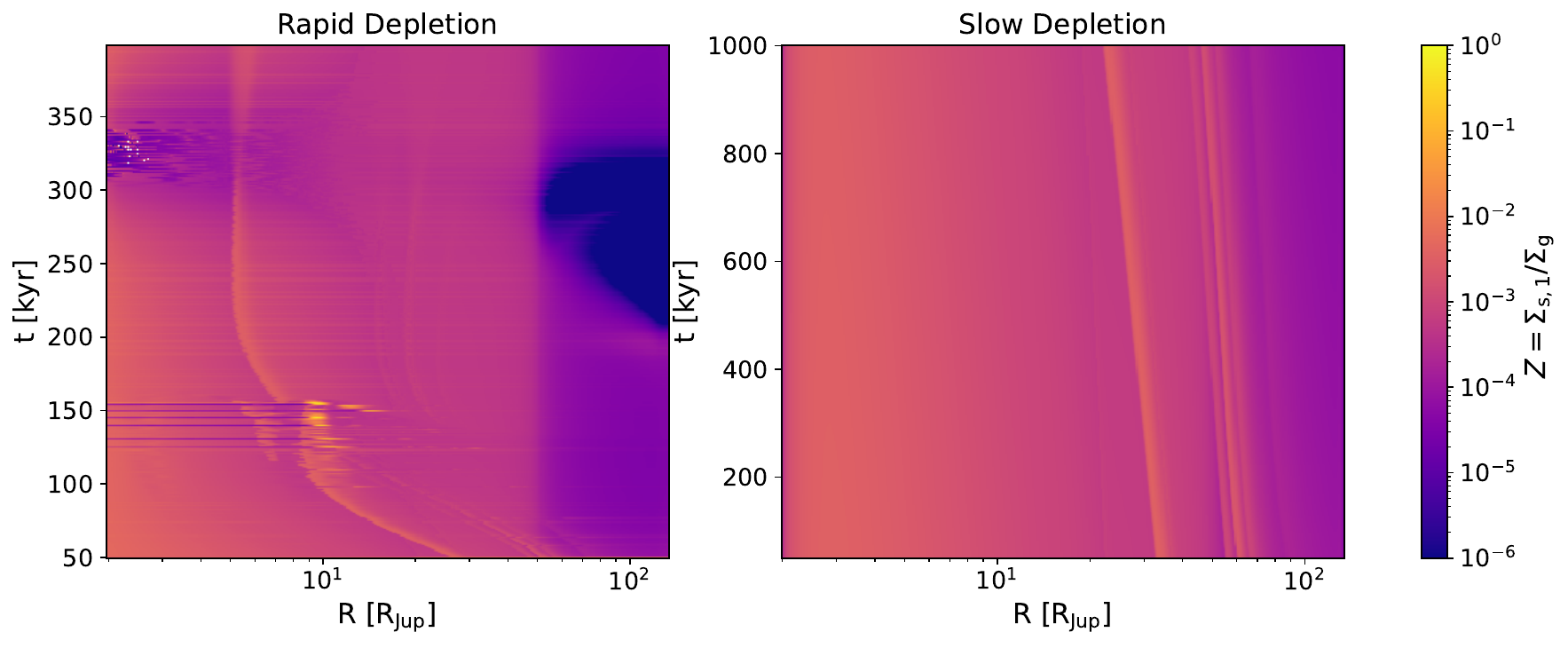}
    \caption{Dust-to-gas ratio of the large grains, $Z = \Sigma_\mathrm{s}/\Sigma_\mathrm{g}$, as a function of radius and time, in the rapidly (left) and slowly (right) depleting nominal cases.}
    \label{app:dtg-noms}
\end{figure*}

\begin{figure*}
    \centering
    \includegraphics[width=\textwidth]{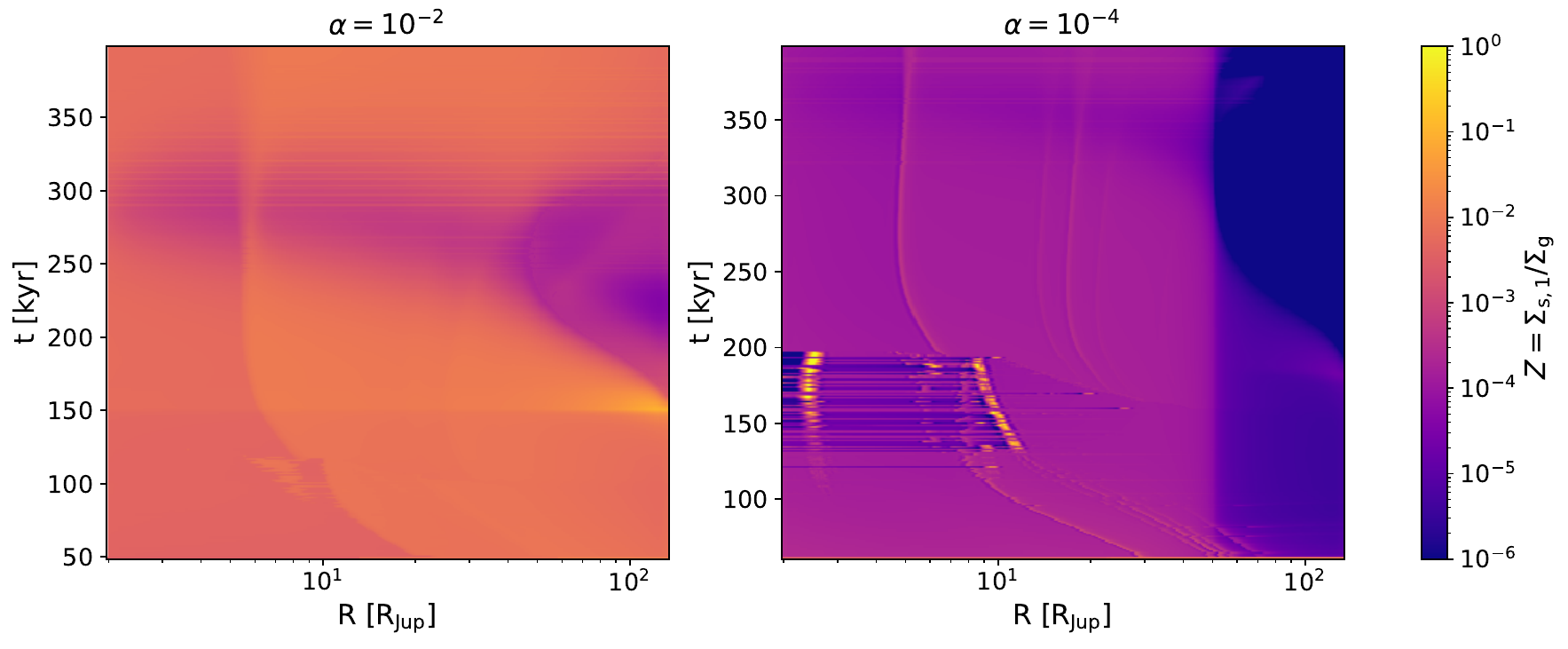}
    \caption{Same as Fig.~\ref{app:dtg-noms}, for the rapidly depleting disk with $\alpha = 10^{-2}$ (left) and $\alpha = 10^{-4}$ (right).}
    \label{app:dtg-alpha}
\end{figure*}

\rev{We report the dust-to-gas ratio used in the streaming instability criterion of Sec.~\ref{sec:si}, $Z = \Sigma_\mathrm{s}/\Sigma_\mathrm{g} = f_\mathrm{m}\Sigma_\mathrm{solid}/\Sigma_\mathrm{g}$, that is, the ratio of the surface densities of the large grains and of the gas, for the nominal cases (Fig.~\ref{app:dtg-noms}) and for the variations of $\alpha$ in the rapidly depleting disk (Fig.~\ref{app:dtg-alpha}).}

\end{appendix}

\end{document}